\newif\ifarxiv \arxivfalse
\IfFileExists{arxiv.flag}{\arxivtrue}{}
\ifarxiv
  \documentclass[preprint,11pt,a4paper,times]{elsarticle}
\else
  \documentclass[final,5p,times,twocolumn]{elsarticle}
\fi

\usepackage{amsmath,amssymb}
\usepackage{graphicx}
\usepackage{booktabs}
\usepackage{siunitx}
\usepackage{xcolor}
\usepackage{tikz}
\usetikzlibrary{arrows.meta,positioning,calc,shapes.geometric}
\definecolor{cblue}{HTML}{2A78D6}
\definecolor{corange}{HTML}{EB6834}
\definecolor{cgreen}{HTML}{1BAF7A}
\definecolor{cgrey}{HTML}{6E6D69}
\definecolor{cink}{HTML}{0B0B0B}
\newcommand{\figfont}{\sffamily\fontsize{7}{8.4}\selectfont}
\newcommand{\figsmall}{\sffamily\fontsize{6.5}{7.6}\selectfont}
\newcommand{\figletter}{\sffamily\bfseries\fontsize{8}{9}\selectfont}
\usepackage[colorlinks=true,linkcolor=blue!50!black,citecolor=blue!50!black,urlcolor=blue!50!black]{hyperref}
\usepackage{lineno}
\newif\ifreview \reviewfalse
\IfFileExists{review.flag}{\reviewtrue}{}
\usepackage[scaled=0.92]{helvet}   %
\usepackage{caption}
\DeclareCaptionLabelSeparator{bar}{\,\textbar\ }
\usepackage{placeins}
\makeatletter
\def\els@aparagraph[#1]#2{\elsparagraph[#1]{#2:}}
\def\els@bparagraph#1{\elsparagraph*{#1:}}
\makeatother

\usepackage{orcidlink}
\ifarxiv
  \usepackage[a4paper,hmargin=22mm,top=25mm,bottom=27mm]{geometry}
  \usepackage[export]{adjustbox}
  \NewCommandCopy{\picspig}{\includegraphics}
  \RenewDocumentCommand{\includegraphics}{O{}m}{\picspig[scale=1.3,#1,max width=\linewidth]{#2}}
  \makeatletter\g@addto@macro\@floatboxreset\centering\makeatother
\fi
\ifreview\linenumbers\fi

\graphicspath{{figures/}}
\newcommand{\vect}[1]{\boldsymbol{#1}}
\newcommand{\code}[1]{\texttt{#1}}
\newcommand{\picsp}{PICSP3D}
\newcommand{\lD}{\lambda_\mathrm{D}}
\newcommand{\wpe}{\omega_\mathrm{pe}}

\ifarxiv
  \makeatletter
  \def\ps@pprintTitle{\let\@oddhead\@empty \let\@evenhead\@empty
    \def\@oddfoot{\reset@font\hfil\thepage\hfil}\let\@evenfoot\@oddfoot}
  \makeatother
\fi

\begin{document}

\begin{frontmatter}

\title{\picsp: a parallel three-dimensional electrostatic particle-in-cell code for plasma--object interaction}

\author[ife]{Sayan Adhikari\,\orcidlink{0000-0002-9316-3292}}
\author[ipr,hbni]{Rakesh Moulick\,\orcidlink{0000-0002-0520-8674}\corref{cor1}}
\ead{rakesh.moulick@cppipr.res.in}
\author[uio]{Rinku Mishra\,\orcidlink{0000-0002-2426-9894}}
\cortext[cor1]{Corresponding author}

\affiliation[ife]{organization={Department of Computational Materials Processing, Institute for Energy Technology},
            addressline={Instituttveien 8},
            postcode={2007},
            city={Kjeller},
            country={Norway}}
\affiliation[ipr]{organization={Centre of Plasma Physics, Institute for Plasma Research},
            addressline={Nazirakhat},
            postcode={782402},
            city={Sonapur, Assam},
            country={India}}
\affiliation[hbni]{organization={Homi Bhabha National Institute},
            addressline = {Training School Complex, Anushaktinagar},
            postcode={400094},
            city={Mumbai},
            country={India}}            
\affiliation[uio]{organization={Department of Physics, University of Oslo},
            addressline={PO Box 1048 Blindern},
            postcode={NO-0316},
            city={Oslo},
            country={Norway}}

\begin{abstract}
We present \picsp, an open-source, non-relativistic electrostatic particle-in-cell code in three
spatial dimensions with three velocity components (3D3V) for low-pressure plasmas interacting with
conducting objects of arbitrary shape, such as spacecraft, probes, dust grains and electrodes. Its
distinctive feature is that objects taken directly from computer-aided design (CAD) are embedded in
a uniform Cartesian grid: their surfaces enter the Poisson equation through second-order
Shortley--Weller cut-cell stencils instead of a first-order staircase, so that no body-fitted mesh
has to be generated and the particle work stays simple and cheap to parallelise. Objects are built
from analytic primitives by constructive solid geometry or imported as triangle meshes (STL)
exported from CAD software; generalised winding numbers make the inside--outside test robust to
overlapping shells and small gaps. Floating conductors charge self-consistently through a
capacitance-matrix method that keeps a single Poisson solve per step, and the Poisson equation is
solved with a conjugate gradient (CG) method preconditioned by geometric multigrid. The code also
provides the Boris pusher in uniform and spatially varying magnetic fields, secondary emission,
photoemission with self-shadowing, Monte Carlo collisions with a neutral background and binary
Coulomb collisions, and it is parallelised with MPI across grid subdomains and OpenMP threads
within each subdomain. We describe the algorithms and the software, verify the code against
analytic results and theory in a test suite and sixteen documented examples, from the Poisson solver to Langmuir probe
characteristics, ion mobility and Coulomb relaxation, and report strong- and weak-scaling
measurements on a 72-core shared-memory node.
\end{abstract}


\end{frontmatter}

\section*{Program summary}
\noindent
\emph{Program title:} \picsp\\[2pt]
\emph{Developer's repository link:} \url{https://github.com/sayanadhikari/picsp}\\[2pt]
\emph{Licensing provisions:} MIT\\[2pt]
\emph{Programming language:} C++20 (solver), Python 3 (pre- and post-processing)\\[2pt]
\emph{External routines/libraries:} MPI, OpenMP; toml++ (bundled); for post-processing NumPy,
Matplotlib, PyVista/VTK\\[2pt]
\emph{Nature of problem:} Kinetic simulation of low-pressure, collisionless and weakly collisional plasmas
interacting with conducting objects of arbitrary shape in three dimensions: charging of floating
and biased objects, sheaths and wakes, current collection by probes, surface emission, plasma
flow past bodies, and plasma dynamics in uniform and spatially varying magnetic fields.\\[2pt]
\emph{Solution method:} Explicit, non-relativistic electrostatic particle-in-cell method on a uniform Cartesian grid
with embedded objects described by signed distance functions (analytic primitives, constructive
solid geometry and triangle meshes). Boris particle push, linear or quadratic B-spline weighting,
Poisson solve by the multigrid-preconditioned conjugate gradient method with Shortley--Weller cut cells,
capacitance-matrix method for floating conductors, null-collision Monte Carlo collisions with a
neutral background and Takizuka--Abe binary Coulomb collisions. Parallelisation by
three-dimensional MPI domain decomposition combined with OpenMP threads; parallel VTK output.\\[2pt]
\emph{Additional comments including restrictions and unusual features:} Electrostatic model with
static external magnetic fields and a non-relativistic particle push. Objects are conductors (floating or biased); dielectric surfaces are not yet modelled. Geometry can be imported directly from CAD (STL) with a
supplied tool that converts units, places the mesh and proposes a grid. Sixteen documented
example cases with analysis scripts reproduce the verification results of this paper.

\section{Introduction}
\label{sec:intro}

The particle-in-cell (PIC) method follows a large number of computational macro-particles in the electromagnetic field that they themselves produce. Charges and currents are deposited on a computational grid, the field equations are solved on that grid, and the fields are interpolated back to the particles to advance them in time. Since the early electrostatic models of Buneman~\cite{Buneman1959} and Dawson~\cite{Dawson1962}, the method has become the standard tool for kinetic plasma physics; its foundations are laid out in the monographs of Birdsall and Langdon~\cite{BirdsallLangdon1991}, 
Hockney and Eastwood~\cite{HockneyEastwood1988} and in the review by Dawson~\cite{Dawson1983}. PIC captures Maxwellian and non-Maxwellian velocity distributions, particle trapping and kinetic instabilities. Since the fields are solved on a grid, the cost of the field solve does not grow with the number of particles, and the particle work, which is local, parallelises well.

Many PIC codes are available, and their design follows their applications. XOOPIC~\cite{Verboncoeur1995}
introduced object-oriented design to electromagnetic PIC in two dimensions and was widely used for
devices and discharge studies. EPOCH~\cite{Arber2015} and SMILEI~\cite{Derouillat2018} are massively parallel
electromagnetic codes centred on laser--plasma interaction and astrophysical plasmas, built on
structured grids. WarpX~\cite{WarpX} addresses a wide range of applications, from particle accelerators and laser--plasma interaction to fusion and astrophysical plasmas, plasma thrusters and spacecraft. The compact code eduPIC~\cite{Donko2021}, available in C, C++ and Rust, is an introductory one-dimensional code for capacitively coupled discharges with Monte Carlo collisions (MCC). PICLas~\cite{Fasoulas2019} couples PIC with direct simulation Monte Carlo on
unstructured high-order meshes for reactive and rarefied plasma flows, and
picFoam~\cite{Kuhn2021} implements electrostatic PIC on the unstructured meshes of OpenFOAM, which makes complex geometries available through the OpenFOAM tool chain. For the interaction of spacecraft with their plasma environment, dedicated codes exist: NASCAP-2k~\cite{Mandell2006} and the open-source SPIS~\cite{Roussel2008} combine surface charging models with particle and fluid descriptions on unstructured meshes, PTetra~\cite{Marchand2012} is a fully kinetic PIC code on tetrahedral meshes for satellites in low Earth orbit, and EMSES~\cite{Miyake2009} is an electromagnetic PIC code on a Cartesian grid with embedded spacecraft bodies. Spacecraft charging itself is reviewed in~\cite{Garrett1981,Lai2011}. Table~\ref{tab:codes} compares the main characteristics of these codes with those of \picsp.

\begin{table*}[t]
\centering
\caption{\textbf{Main characteristics of the PIC codes discussed in the text.} EM, electromagnetic; ES, electrostatic.}
\label{tab:codes}
\small
\begin{tabular}{@{}llllll@{}}
\toprule
Code & Fields & Dimensions & Grid & Objects & Main applications \\
\midrule
XOOPIC~\cite{Verboncoeur1995} & EM, ES & 2D & structured & grid-aligned boundaries & devices, discharges \\
EPOCH~\cite{Arber2015} & EM & 1D--3D & Cartesian & -- & laser--plasma interaction \\
SMILEI~\cite{Derouillat2018} & EM & 1D--3D & Cartesian & -- & laser--plasma, astrophysics \\
WarpX~\cite{WarpX} & EM, ES & 1D--3D & Cartesian & embedded boundaries & accelerators, laser and fusion plasmas \\
eduPIC~\cite{Donko2021} & ES & 1D & uniform & planar electrodes & capacitive discharges \\
PICLas~\cite{Fasoulas2019} & EM, ES & 3D & unstructured & body-fitted mesh & reactive and rarefied flows \\
picFoam~\cite{Kuhn2021} & ES & 3D & unstructured & body-fitted mesh & low-temperature plasmas \\
SPIS~\cite{Roussel2008} & ES & 3D & unstructured & body-fitted mesh & spacecraft charging \\
PTetra~\cite{Marchand2012} & ES & 3D & unstructured & body-fitted mesh & spacecraft in low Earth orbit \\
EMSES~\cite{Miyake2009} & EM & 3D & Cartesian & staircase & spacecraft--plasma interaction \\
\picsp & ES & 3D & Cartesian & cut cells, CAD (STL) & plasma--object interaction \\
\bottomrule
\end{tabular}
\end{table*}

While unstructured meshes represent complex bodies accurately, mesh generation becomes part of every new case, and domain decomposition and particle tracking on such meshes add to the complexity and to the cost per particle compared with a uniform grid. Cartesian codes avoid these costs but usually represent
objects by a staircase of grid nodes, which is only first-order accurate at the surface and
handles thin structures such as solar panels or booms poorly. Embedded-boundary (cut-cell)
discretisations, which modify the stencil only next to the surface~\cite{ShortleyWeller1938},
combine the efficiency of a uniform grid with an accurate representation of complex boundaries.
For simulation codes in general, open availability together with documented verification is
widely recognised as essential for reproducible results and for building on previous work.

Many problems in space and laboratory plasmas share one structure: a low-pressure,
collisionless or weakly collisional plasma surrounds conducting bodies whose shape matters.
Examples are the charging of spacecraft and of the instruments they carry~\cite{Garrett1981,Lai2011},
current collection by Langmuir and other probes, the charging of dust grains, and electrodes and
walls in gas discharges. These problems need a kinetic description of the sheath, self-consistent
charging of floating conductors, surface emission, and a geometry that can be taken from
engineering drawings without building a body-fitted mesh for every case.

\picsp\ is a new, open-source code designed for electrostatic plasma--object
simulations on a uniform Cartesian grid. It combines:
\begin{itemize}
\item embedded objects described by signed distance functions, from analytic primitives combined
  by constructive solid geometry to triangle meshes imported from CAD software, with inside--outside tests
  based on generalised winding numbers~\cite{Jacobson2013,Barill2018} (the number of times the
  surface wraps around a point: one inside, zero outside);
\item a second-order (Shortley--Weller~\cite{ShortleyWeller1938}) cut-cell treatment of object
  surfaces in a multigrid-preconditioned conjugate gradient Poisson solver;
\item floating and biased conductors, electrically connected groups and swept probe biases, with a
  capacitance-matrix method that keeps one Poisson solve per step;
\item surface processes: absorption with per-panel current densities, secondary emission
  and photoemission with self-shadowing;
\item uniform and spatially varying static magnetic fields from analytic sources;
\item Monte Carlo collisions with a neutral background (elastic scattering, charge
  exchange, excitation and ionisation), and binary Coulomb collisions;
\item hybrid MPI and OpenMP parallelism, parallel VTK output and a Python post-processing package.
\end{itemize}
The distinctive feature of \picsp\ is this combination: conducting objects of arbitrary shape,
taken directly from CAD, in a low-pressure, collisionless or weakly collisional plasma, with
second-order surfaces on a uniform grid that keeps the particle work cheap and simple to
parallelise. Unstructured-mesh codes such as SPIS, PTetra or picFoam fit the surface with the mesh
instead, and Cartesian codes such as EMSES usually represent bodies by staircases. WarpX also offers embedded boundaries on its Cartesian grids, in a large code aimed mainly at accelerator, laser--plasma and fusion applications on large CPU and GPU systems; \picsp\ combines such boundaries with objects imported from CAD, self-consistently charged floating conductors and surface emission, which are needed for plasma--object problems, in a compact code for CPU clusters.

The code is written in C++20, has no dependencies beyond MPI and OpenMP, and is distributed under
the MIT licence together with a test suite, a continuous-integration pipeline and sixteen
documented examples, each of which compares its result with the corresponding established theory. The remainder of this
paper describes the software and algorithms (Section~\ref{sec:software}), the verification tests
(Section~\ref{sec:validation}) and the parallel performance (Section~\ref{sec:performance}), and
closes with a discussion of limitations and planned developments (Section~\ref{sec:discussion}).

\section{Software description}
\label{sec:software}

\subsection{Overview and the PIC cycle}

\begin{figure*}[tp]
\centering
\ifarxiv\resizebox{\linewidth}{!}{\begin{tikzpicture}[
  font=\figfont,
  box/.style={rounded corners=2pt, draw=#1, line width=0.5pt, fill=#1!9, align=center,
              text width=2.05cm, minimum height=0.95cm, inner sep=2pt},
  box/.default=cblue,
  head/.style={font=\figfont\bfseries},
  flow/.style={-{Stealth[length=1.6mm,width=1.3mm]}, line width=0.6pt, draw=cink!75},
  mod/.style={rounded corners=1.5pt, draw=cink!35, fill=white, line width=0.4pt,
              minimum width=1.32cm, minimum height=0.46cm, inner sep=1pt, font=\figsmall},
  lab/.style={font=\figletter, anchor=north west, inner sep=0pt}]

\begin{scope}
\node[lab] at (-4.25, 2.95) {a};
\def\rx{2.75}\def\ry{1.82}
\node[box=corange] (fld)  at ({\rx*cos(150)},{\ry*sin(150)}) {{\bfseries Field solve}\\MG-PCG Poisson\\cut cells, conductors};
\node[box]         (push) at ({\rx*cos(90)}, {\ry*sin(90)})  {{\bfseries Push}\\Boris, gather $\boldsymbol{E}$, $\boldsymbol{B}$\\surface crossing};
\node[box=cgreen]  (surf) at ({\rx*cos(30)}, {\ry*sin(30)})  {{\bfseries Surface processes}\\charging, SEE\\photoemission};
\node[box]         (bnd)  at ({\rx*cos(-30)},{\ry*sin(-30)}) {{\bfseries Boundaries}\\injection, walls\\MPI migration};
\node[box]         (coll) at ({\rx*cos(-90)},{\ry*sin(-90)}) {{\bfseries Collisions}\\MCC (neutrals)\\binary Coulomb};
\node[box=corange] (dep)  at ({\rx*cos(-150)},{\ry*sin(-150)}) {{\bfseries Deposit}\\cell sorting\\charge density $\rho$};
\draw[flow] (push.east) to[bend left=18] (surf.north);
\draw[flow] (surf.south) -- (bnd.north);
\draw[flow] (bnd.south) to[bend left=18] (coll.east);
\draw[flow] (coll.west) to[bend left=18] (dep.south);
\draw[flow] (dep.north) -- (fld.south);
\draw[flow] (fld.north) to[bend left=18] (push.west);
\node[align=center] at (0,0.08) {{\bfseries One time step $\Delta t$}\\[1pt]{\figsmall MPI subdomains, each with}\\{\figsmall OpenMP threads}};
\begin{scope}[shift={(-2.2,-2.75)}]
  \foreach \c/\t [count=\i] in {cblue/particles, corange/fields, cgreen/objects}{
    \node[draw=\c, fill=\c!9, line width=0.5pt, minimum size=1.8mm, inner sep=0pt, rounded corners=0.5pt]
      at ({(\i-1)*1.55},0) {};
    \node[anchor=west, font=\figsmall] at ({(\i-1)*1.55+0.12},0) {\t};}
\end{scope}
\end{scope}

\begin{scope}[shift={(5.05,0)}]
\node[lab] at (-0.85, 2.95) {b};
\node[box=cgrey, text width=4.15cm, minimum height=0.62cm] (in) at (1.95,2.45)
  {{\bfseries Input}\\ TOML case file, STL geometry};
\node[rounded corners=2pt, draw=cblue, fill=cblue!6, line width=0.5pt,
      minimum width=4.35cm, minimum height=2.42cm] (core) at (1.95,0.28) {};
\node[anchor=north west, font=\figfont\bfseries] at ([xshift=2pt,yshift=-1.5pt]core.north west) {\texttt{picsp3d}};
\node[anchor=north east, font=\figsmall, text=cink!70] at ([xshift=-2pt,yshift=-2.5pt]core.north east) {C++20, MPI + OpenMP};
\foreach \n [count=\k from 0] in {config, parallel, grid, geometry, fields, particles, objects, collisions, io}{
  \pgfmathtruncatemacro{\r}{\k/3}\pgfmathtruncatemacro{\c}{mod(\k,3)}
  \node[mod] at ({0.5+\c*1.45},{0.72-\r*0.6}) {\texttt{\n}};}
\node[box=cgrey, text width=4.15cm, minimum height=0.62cm] (out) at (1.95,-1.88)
  {{\bfseries Output}\\ parallel VTK fields, histories,\\ tracks, checkpoints};
\node[box=cgreen, text width=1.85cm, minimum height=5.0cm] (post) at (6.05,0.22) {};
\node[anchor=north, font=\figfont\bfseries] at ([yshift=-2pt]post.north) {\texttt{picsp\_post}};
\node[anchor=north, align=center, font=\figsmall, text width=1.85cm] at ([yshift=-15pt]post.north)
  {Python\\[6pt] slices, profiles\\and histories\\[4pt] animations\\[4pt] Blender renders\\[4pt] CAD mesh\\import\\[4pt] geometry check};
\draw[flow] (in) -- (core);
\draw[flow] (core) -- (out);
\draw[flow] (out.east) -- (out.east -| post.west) node[midway, above, font=\figsmall] {reads};
\draw[flow] (in.east -| post.west) -- (in.east) node[midway, below, font=\figsmall, align=center] {places\\STL};
\draw[flow, densely dashed] ([xshift=6pt]out.west) to[out=180, in=180, looseness=1.6]
  node[pos=0.5, left=1pt, font=\figsmall, text=cink!70] {restart} ([yshift=-0.55cm]core.west);
\end{scope}
\end{tikzpicture}}\else\begin{tikzpicture}[
  font=\figfont,
  box/.style={rounded corners=2pt, draw=#1, line width=0.5pt, fill=#1!9, align=center,
              text width=2.05cm, minimum height=0.95cm, inner sep=2pt},
  box/.default=cblue,
  head/.style={font=\figfont\bfseries},
  flow/.style={-{Stealth[length=1.6mm,width=1.3mm]}, line width=0.6pt, draw=cink!75},
  mod/.style={rounded corners=1.5pt, draw=cink!35, fill=white, line width=0.4pt,
              minimum width=1.32cm, minimum height=0.46cm, inner sep=1pt, font=\figsmall},
  lab/.style={font=\figletter, anchor=north west, inner sep=0pt}]

\begin{scope}
\node[lab] at (-4.25, 2.95) {a};
\def\rx{2.75}\def\ry{1.82}
\node[box=corange] (fld)  at ({\rx*cos(150)},{\ry*sin(150)}) {{\bfseries Field solve}\\MG-PCG Poisson\\cut cells, conductors};
\node[box]         (push) at ({\rx*cos(90)}, {\ry*sin(90)})  {{\bfseries Push}\\Boris, gather $\boldsymbol{E}$, $\boldsymbol{B}$\\surface crossing};
\node[box=cgreen]  (surf) at ({\rx*cos(30)}, {\ry*sin(30)})  {{\bfseries Surface processes}\\charging, SEE\\photoemission};
\node[box]         (bnd)  at ({\rx*cos(-30)},{\ry*sin(-30)}) {{\bfseries Boundaries}\\injection, walls\\MPI migration};
\node[box]         (coll) at ({\rx*cos(-90)},{\ry*sin(-90)}) {{\bfseries Collisions}\\MCC (neutrals)\\binary Coulomb};
\node[box=corange] (dep)  at ({\rx*cos(-150)},{\ry*sin(-150)}) {{\bfseries Deposit}\\cell sorting\\charge density $\rho$};
\draw[flow] (push.east) to[bend left=18] (surf.north);
\draw[flow] (surf.south) -- (bnd.north);
\draw[flow] (bnd.south) to[bend left=18] (coll.east);
\draw[flow] (coll.west) to[bend left=18] (dep.south);
\draw[flow] (dep.north) -- (fld.south);
\draw[flow] (fld.north) to[bend left=18] (push.west);
\node[align=center] at (0,0.08) {{\bfseries One time step $\Delta t$}\\[1pt]{\figsmall MPI subdomains, each with}\\{\figsmall OpenMP threads}};
\begin{scope}[shift={(-2.2,-2.75)}]
  \foreach \c/\t [count=\i] in {cblue/particles, corange/fields, cgreen/objects}{
    \node[draw=\c, fill=\c!9, line width=0.5pt, minimum size=1.8mm, inner sep=0pt, rounded corners=0.5pt]
      at ({(\i-1)*1.55},0) {};
    \node[anchor=west, font=\figsmall] at ({(\i-1)*1.55+0.12},0) {\t};}
\end{scope}
\end{scope}

\begin{scope}[shift={(5.05,0)}]
\node[lab] at (-0.85, 2.95) {b};
\node[box=cgrey, text width=4.15cm, minimum height=0.62cm] (in) at (1.95,2.45)
  {{\bfseries Input}\\ TOML case file, STL geometry};
\node[rounded corners=2pt, draw=cblue, fill=cblue!6, line width=0.5pt,
      minimum width=4.35cm, minimum height=2.42cm] (core) at (1.95,0.28) {};
\node[anchor=north west, font=\figfont\bfseries] at ([xshift=2pt,yshift=-1.5pt]core.north west) {\texttt{picsp3d}};
\node[anchor=north east, font=\figsmall, text=cink!70] at ([xshift=-2pt,yshift=-2.5pt]core.north east) {C++20, MPI + OpenMP};
\foreach \n [count=\k from 0] in {config, parallel, grid, geometry, fields, particles, objects, collisions, io}{
  \pgfmathtruncatemacro{\r}{\k/3}\pgfmathtruncatemacro{\c}{mod(\k,3)}
  \node[mod] at ({0.5+\c*1.45},{0.72-\r*0.6}) {\texttt{\n}};}
\node[box=cgrey, text width=4.15cm, minimum height=0.62cm] (out) at (1.95,-1.88)
  {{\bfseries Output}\\ parallel VTK fields, histories,\\ tracks, checkpoints};
\node[box=cgreen, text width=1.85cm, minimum height=5.0cm] (post) at (6.05,0.22) {};
\node[anchor=north, font=\figfont\bfseries] at ([yshift=-2pt]post.north) {\texttt{picsp\_post}};
\node[anchor=north, align=center, font=\figsmall, text width=1.85cm] at ([yshift=-15pt]post.north)
  {Python\\[6pt] slices, profiles\\and histories\\[4pt] animations\\[4pt] Blender renders\\[4pt] CAD mesh\\import\\[4pt] geometry check};
\draw[flow] (in) -- (core);
\draw[flow] (core) -- (out);
\draw[flow] (out.east) -- (out.east -| post.west) node[midway, above, font=\figsmall] {reads};
\draw[flow] (in.east -| post.west) -- (in.east) node[midway, below, font=\figsmall, align=center] {places\\STL};
\draw[flow, densely dashed] ([xshift=6pt]out.west) to[out=180, in=180, looseness=1.6]
  node[pos=0.5, left=1pt, font=\figsmall, text=cink!70] {restart} ([yshift=-0.55cm]core.west);
\end{scope}
\end{tikzpicture}\fi
\caption{\textbf{Structure of \picsp.} \textbf{a}, One time step (MG-PCG: multigrid-preconditioned conjugate gradients; SEE: secondary electron emission; MCC: Monte Carlo collisions). The stages run in the order of the arrows; particle stages are blue, grid stages orange and the plasma--object coupling green. Diagnostics are written after the field solve. \textbf{b}, Software components and data flow: a case is one TOML file with optional STL geometry; the solver library writes parallel VTK fields, time histories, particle tracks and checkpoints, which the Python package \code{picsp\_post} turns into figures, animations and renders. The same package places CAD meshes for the input (Section~\ref{sec:objects}). The grid is divided into MPI subdomains, and the work within each subdomain is shared by OpenMP threads.}
\label{fig:cycle}
\end{figure*}
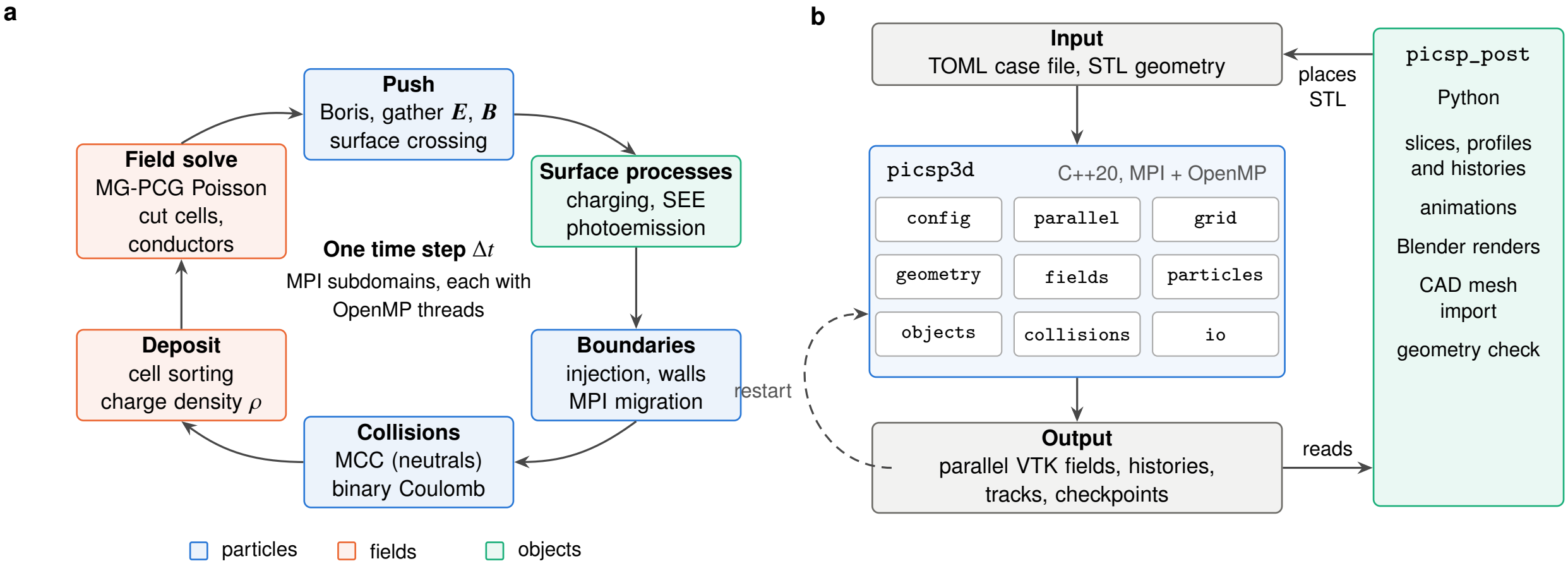

\picsp\ solves the electrostatic Vlasov--Poisson system for an arbitrary number of charged species in SI
units. Each species $s$ is represented by macro-particles of charge $q_s w$ and mass $m_s w$, where
the weight $w$ is the number of physical particles per macro-particle. Positions are stored at
integer and velocities at half-integer time levels (standard leapfrog scheme). One time step
(Fig.~\ref{fig:cycle}) consists of the following stages:
\begin{enumerate}
\item gather $\vect{E}$ (and $\vect{B}$ where it varies in space) at the particle positions,
  advance velocities with the Boris scheme and then positions; particles whose path may cross an
  object surface are tested for intersection;
\item process surface hits: absorbed particles charge their conductor and are attributed to a
  surface panel; secondary electrons are emitted; photoelectrons are emitted from sunlit panels;
\item apply the particle condition of each domain face: periodic, absorbing,
  reflecting, or open, where the ambient plasma is also injected (Section~\ref{sec:outer}).
  Particles that have left their MPI subdomain are then passed to the neighbouring rank;
\item collide
  particles with the neutral background (MCC) and with each other (binary Coulomb collisions);
\item sort particles by cell (every $N_\mathrm{sort}$ steps; Section~\ref{sec:push}) and deposit the charge density;
\item solve the Poisson equation including the potentials of floating conductors and compute
  $\vect{E} = -\nabla\phi + \vect{E}_0$.
\end{enumerate}
Each stage is timed separately; the timers are reported at the end of a run and are used for the
performance analysis in Section~\ref{sec:performance}.

\subsection{Code structure, input and case layout}

The solver is a C++20 library with a thin executable. Its modules correspond to the stages of the cycle: configuration (\code{config}), domain decomposition (\code{parallel}), distributed node fields with ghost layers (\code{grid}), geometry (\code{geometry}), field solver and conductors (\code{fields}), particles, samplers and boundaries (\code{particles}), surface panels, charging and emission (\code{objects}), collisions (\code{collisions}) and parallel VTK output (\code{io}). A Python package, \code{picsp\_post}, reads the output and produces figures, animations and 3D
renderings; it also contains the CAD import tool described in Section~\ref{sec:objects}.

A case is a single input file in TOML format, optionally accompanied by geometry files. It is organised in sections, listed in Table~\ref{tab:input}. All quantities are in SI units unless the key states otherwise (temperatures in eV, masses in atomic or electron masses). The code is started with \code{mpirun -np N picsp3d input.toml}; the option \code{--check} sets up the geometry, the solver and the particles, writes the geometry, and stops, so that a case can be inspected before it is run, and \code{--restart} continues from a checkpoint.

At start-up, the code prints a summary of the case, including the Debye length, plasma frequency, the resolution in units of both and warnings for poorly resolved cases, for example a cell size $\Delta x > 3.4\,\lD$, above which finite-grid heating becomes strong~\cite{BirdsallLangdon1991}, a time step $\wpe\Delta t > 0.25$, above which the phase error of the leapfrog scheme grows (it is unstable for $\wpe\Delta t > 2$), or $\omega_c\Delta t > 0.5$, which resolves a gyration by fewer than about 13 steps; it also prints the multigrid hierarchy, every object's extent in cells, and the capacitance matrix of the conductors.

\begin{table}[tbp]
\centering
\caption{\textbf{Sections of the input file.} All quantities are in SI units unless a key states otherwise.}
\label{tab:input}
\footnotesize
\begin{tabular}{@{}lp{0.68\columnwidth}@{}}
\toprule
section & content \\
\midrule
\code{[grid]} & number of cells and cell size, in metres or Debye lengths \\
\code{[time]} & time step (also in units of $\wpe^{-1}$) and duration \\
\code{[boundaries]} & field and particle condition of each domain face \\
\code{[fields]} & uniform $\vect{E}_0$ and $\vect{B}_0$, frame velocity, analytic magnetic sources \\
\code{[[species]]} & one table per species: charge, mass, density, temperature, distribution, loading \\
\code{[[objects]]} & embedded bodies: shape or STL file, placement, conductor group, bias, emission \\
\code{[collisions]} & neutral background and MCC processes with their cross sections \\
\code{[coulomb]} & binary Coulomb collisions \\
\code{[solver]} & tolerance, multigrid and cut-cell options \\
\code{[numerics]} & shape function, sort interval, sub-cycling \\
\code{[parallel]} & MPI process grid and OpenMP threads \\
\code{[output]} & fields, surfaces, histories, tracks and checkpoints \\
\bottomrule
\end{tabular}
\end{table}

\subsection{Particle initialisation and injection}

Particles of a species are loaded uniformly in the domain or in a sub-region, outside objects, with \code{ppc} macro-particles per cell or a prescribed weight (key \code{weight}, the number of physical particles per macro-particle). Positions are random or drawn from a Halton sequence (``quiet start'', \code{load = "quiet"}); this low-discrepancy sequence~\cite{Halton1960} fills space more evenly than random numbers and reduces the initial noise; a sinusoidal density and velocity perturbation can be imposed for wave studies. Thermal velocities are sampled from one of a Maxwellian, a bi-Maxwellian with an arbitrary anisotropy axis, a ring distribution, a cold beam, or a kappa distribution~\cite{Livadiotis2013}, which is sampled as a multivariate Student $t$ distribution with $\nu = 2\kappa - 1$ degrees of freedom scaled to the kinetic temperature~\cite{AbdulMace2014}. The distribution is chosen with the key \code{distribution}. A drift velocity can be added to any of them.

Open boundaries inject, for every species with \code{inject = true}, the one-sided flux
$n\langle \upsilon_n H(\upsilon_n)\rangle$ of the ambient distribution. Because faster particles cross a face more often, the normal velocity of the injected particles follows $\upsilon_n f(\upsilon_n)$ rather than $f(\upsilon_n)$ (flux weighting). For drifting Maxwellians the
flux-weighted normal velocity is sampled exactly with a tabulated inverse cumulative distribution; other distributions use rejection sampling. Injection times are randomised within the step. Emitted particles (photoelectrons and secondaries) are drawn from a flux-weighted half-Maxwellian about the local surface normal.

\subsection{Particle push}
\label{sec:push}

Velocities are advanced with the Boris scheme~\cite{Boris1970,Qin2013}:
\begin{equation}
\begin{aligned}
\vect{\upsilon}^- &= \vect{\upsilon}^{n-1/2} + \frac{q\Delta t}{2m}\vect{E}, &
\vect{\upsilon}' &= \vect{\upsilon}^- + \vect{\upsilon}^-\times\vect{t},\\
\vect{\upsilon}^+ &= \vect{\upsilon}^- + \vect{\upsilon}'\times\vect{s}, &
\vect{\upsilon}^{n+1/2} &= \vect{\upsilon}^+ + \frac{q\Delta t}{2m}\vect{E},
\end{aligned}
\end{equation}
with $\vect{t} = q\vect{B}\Delta t/2m$ and $\vect{s} = 2\vect{t}/(1+t^2)$, followed by
$\vect{x}^{n+1} = \vect{x}^n + \Delta t\,\vect{\upsilon}^{n+1/2}$. When $\vect{B}$ varies in space,
$\vect{t}$ and $\vect{s}$ are formed per particle from the interpolated field. For a frame moving
with velocity $\vect{u}$ (for example a spacecraft) the motional field $-\vect{u}\times\vect{B}_0$
is added to $\vect{E}_0$. Heavy species can be sub-cycled, i.e.\ pushed every $N$ steps with a time step $N\Delta t$. The push loop runs over structure-of-arrays particle storage and is vectorised. Every $N_\mathrm{sort}$ steps (default 20) the particles are reordered by cell with a counting sort, so that particles in the same cell are neighbours in memory and the gather and deposit access the grid contiguously. The sort is stable and produces the same particle order for any number of threads (Section~\ref{sec:perf-sort}).

\subsection{Particle--surface interaction}
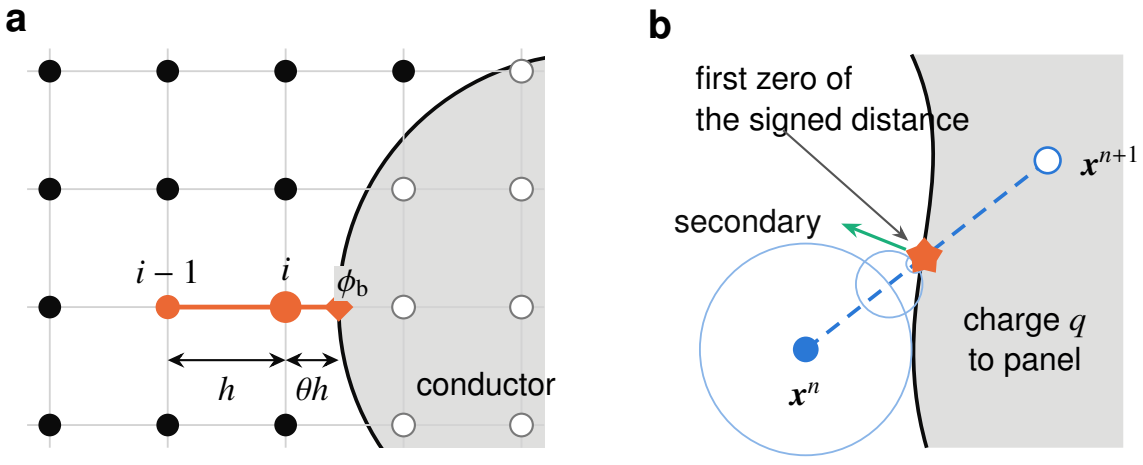
\begin{figure}[tbp]
\centering
\begin{tikzpicture}[font=\figfont,
  free/.style={circle, fill=cink, inner sep=0pt, minimum size=1.5mm},
  cond/.style={circle, draw=cink!55, fill=white, line width=0.4pt, inner sep=0pt, minimum size=1.5mm},
  lab/.style={font=\figletter, anchor=north west, inner sep=0pt},
  dim/.style={{Stealth[length=1.1mm,width=1mm]}-{Stealth[length=1.1mm,width=1mm]}, line width=0.4pt, draw=cink}]
\def\h{0.78}
\begin{scope}
\node[lab] at (-0.3,2.75) {a};
\begin{scope}
  \clip (-0.15,-0.15) rectangle (4*\h+0.15,3*\h+0.15);
  \fill[cgrey!22] (4.6*\h,1.0*\h) circle (2.15*\h);
  \draw[cink, line width=0.7pt] (4.6*\h,1.0*\h) circle (2.15*\h);
  \foreach \i in {0,...,4} \draw[cink!18, line width=0.35pt] (\i*\h,-0.15) -- (\i*\h,3*\h+0.15);
  \foreach \j in {0,...,3} \draw[cink!18, line width=0.35pt] (-0.15,\j*\h) -- (4*\h+0.15,\j*\h);
\end{scope}
\foreach \i in {0,...,4}\foreach \j in {0,...,3}{
  \pgfmathsetmacro{\d}{sqrt((\i-4.6)^2+(\j-1.0)^2)}
  \pgfmathparse{\d<2.15?1:0}
  \ifnum\pgfmathresult=1 \node[cond] at (\i*\h,\j*\h) {}; \else \node[free] at (\i*\h,\j*\h) {}; \fi}
\pgfmathsetmacro{\xb}{4.6-sqrt(2.15^2-0)}  %
\node[circle, fill=corange, inner sep=0pt, minimum size=2.1mm] (ni) at (2*\h,1*\h) {};
\draw[corange, line width=0.9pt] (1*\h,1*\h) -- (\xb*\h,1*\h);
\node[circle, fill=corange, inner sep=0pt, minimum size=1.6mm] at (1*\h,1*\h) {};
\node[diamond, fill=corange, inner sep=0pt, minimum size=2.0mm] at (\xb*\h,1*\h) {};
\node[above=1pt, font=\figsmall] at (1*\h,1*\h) {$i-1$};
\node[above=1.5pt, font=\figsmall] at (2*\h,1*\h) {$i$};
\node[above right=1pt and -1pt, font=\figsmall, fill=cgrey!22, inner sep=0.5pt] at (\xb*\h,1*\h) {$\phi_\mathrm{b}$};
\draw[dim] (1*\h,0.55*\h) -- node[below=-0.5pt, font=\figsmall] {$h$} (2*\h,0.55*\h);
\draw[dim] (2*\h,0.55*\h) -- node[below=-0.5pt, font=\figsmall] {$\theta h$} (\xb*\h,0.55*\h);
\node[font=\figsmall, align=center] at (3.7*\h,0.35*\h) {conductor};
\end{scope}
\begin{scope}[shift={(4.25,0)}]
\node[lab] at (-0.3,2.75) {b};
\fill[cgrey!22] (1.55,-0.15) .. controls (1.25,0.9) and (1.85,1.6) .. (1.45,2.45) -- (2.85,2.45) -- (2.85,-0.15) -- cycle;
\draw[cink, line width=0.7pt] (1.55,-0.15) .. controls (1.25,0.9) and (1.85,1.6) .. (1.45,2.45);
\coordinate (a) at (0.75,0.5); \coordinate (b) at (2.35,1.75);
\draw[cblue, line width=0.7pt, densely dashed] (a) -- (b);
\foreach \t/\r in {0/0.70, 0.345/0.22, 0.453/0.06}{
  \draw[cblue!55, line width=0.35pt] ($(a)!\t!(b)$) circle (\r);}
\node[circle, fill=cblue, inner sep=0pt, minimum size=1.7mm, label={[font=\figsmall]below:$\boldsymbol{x}^{n}$}] at (a) {};
\node[circle, draw=cblue, fill=white, line width=0.5pt, inner sep=0pt, minimum size=1.7mm,
      label={[font=\figsmall]right:$\boldsymbol{x}^{n+1}$}] at (b) {};
\node[star, star points=5, fill=corange, inner sep=0pt, minimum size=2.6mm] (hit) at ($(a)!0.49!(b)$) {};
\node[font=\figsmall, align=left, anchor=north west] at (-0.1,2.5) {first zero of\\the signed distance};
\draw[-{Stealth[length=1.1mm]}, line width=0.4pt, cink!70] (0.6,1.95) -- ([xshift=-1pt,yshift=1pt]hit.north west);
\draw[-{Stealth[length=1.3mm]}, line width=0.6pt, cgreen] (hit) -- ++(-0.55,0.22) node[left, font=\figsmall, text=cink] {secondary};
\node[font=\figsmall, align=center] at (2.2,0.55) {charge $q$\\to panel};
\end{scope}
\end{tikzpicture}
\caption{\textbf{Embedded boundaries on the uniform grid.} \textbf{a}, Shortley--Weller stencil: the free node $i$ (orange) next to a conductor uses the surface point at the distance $\theta h$, where the potential is $\phi_\mathrm{b}$, in place of its neighbour inside the object (open circles). \textbf{b}, A particle step from $\boldsymbol{x}^n$ to $\boldsymbol{x}^{n+1}$ is searched for the first zero of the signed distance by sphere tracing (circles); at the hit the charge is given to the surface panel, which may emit secondaries.}
\label{fig:cutcell}
\end{figure}

Particles are tested for collisions with objects only if the start or end cell of their step is flagged as close to a surface. For these, the segment from the old to the new position is searched for the first crossing of the zero level of the signed distance function by sphere tracing~\cite{Hart1996} (Fig.~\ref{fig:cutcell}b), which resolves surfaces exactly, including sheets thinner than a cell. Sphere tracing uses the property of the signed distance $d$ that a ball of radius $|d(\vect{x})|$ around $\vect{x}$ contains no surface: starting from $\vect{x}^n$, the point is moved along the step by $d$, which can never overshoot the surface, until $d$ falls below a small tolerance (a hit) or the end of the step is reached. At a hit the particle is removed, its charge is added to the conductor and to the nearest surface panel, and emission is started there (Section~\ref{sec:objects}).

\subsection{Weighting}

Charge deposition and field interpolation use the same B-spline shape function, either linear (cloud-in-cell) or quadratic (triangular-shaped cloud), selected with \code{shape\_order = 1} or \code{2} in \code{[numerics]}, which makes the scheme free of self-forces and conserves momentum~\cite{BirdsallLangdon1991,HockneyEastwood1988}. Such momentum-conserving schemes do not conserve energy exactly; the resulting numerical heating is small when the Debye length is resolved~\cite{BirdsallLangdon1991}. Each OpenMP thread deposits into a private buffer; the buffers are summed in parallel, ghost-layer contributions are added to their owners across ranks and the ghost layers are then refreshed.

\subsection{Field solver}
\label{sec:solver}

\paragraph{Discretisation} The Poisson equation $-\nabla^2\phi = \rho/\varepsilon_0$ is
discretised with the standard second-order seven-point stencil (each node and its six neighbours) on the nodes of the grid.  Nodes inside objects are Dirichlet nodes held at the conductor potential. They carry no unknowns, so only the free nodes enter the linear system; the surface itself enters through the stencils of the free nodes next to it. Free nodes adjacent to a surface use the
Shortley--Weller stencil~\cite{ShortleyWeller1938}, a finite-difference stencil that uses the true distance to the surface in place of the neighbouring grid node: if the surface cuts the link to the neighbour in direction $+x$ at the fraction $\theta$ of the cell size $h$ (Fig.~\ref{fig:cutcell}a), the second derivative is
\begin{equation}
\frac{\partial^2\phi}{\partial x^2}\bigg|_i \approx \frac{2}{h^2}\left[
\frac{\phi_\mathrm{b}}{\theta(1+\theta)} + \frac{\phi_{i-1}}{1+\theta} - \frac{\phi_i}{\theta}\right],
\end{equation}
where $\phi_\mathrm{b}$ is the conductor potential and $\theta$ is found by bisection on the exact signed distance. Nodes with $\theta < 0.1$ are moved onto the surface to avoid ill-conditioned rows. This treatment is second-order accurate at the boundary, compared with first order for a staircase, and yields third-order convergence of the potential near a sphere (Section~\ref{sec:val-poisson}). Domain faces can be periodic, Dirichlet or Neumann; Neumann rows are scaled by the control-volume fraction so that the staircase operator remains symmetric. Fully periodic and all-Neumann problems are singular; the right-hand side is projected onto the range of the operator and the solution has zero mean.

\paragraph{Solver} The linear system is solved by the conjugate gradient method (CG) preconditioned with one geometric multigrid V(2,2) cycle~\cite{Trottenberg2001}: red--black Gauss--Seidel smoothing in symmetric order, full-weighting restriction $R = P^\mathsf{T}/8$, trilinear prolongation $P$ and rediscretised coarse operators; the restriction is the transpose of the prolongation scaled by $1/8$, so that a coarse value is a weighted average of the surrounding fine values. A level is coarsened only if every MPI rank owns an even number of at least four cells per axis, so that every rank keeps at least two cells per axis on the coarser level; the coarsest level is smoothed $\min(N_\mathrm{c}, \max(4, n^2/4))$ times, where $n$ is its largest cell count per axis and $N_\mathrm{c}$ a user limit (default 40). The cut-cell operator is mildly non-symmetric; CG converges well in practice, and the solver switches automatically to the stabilised biconjugate gradient method (BiCGStab)~\cite{vanderVorst1992} if it stalls: when CG has not reached the tolerance within the maximum number of iterations (default 500) on a grid with cut cells, the solve continues from the current iterate with multigrid-preconditioned BiCGStab, which does not require a symmetric operator. BiCGStab can also be selected from the start. Each solve starts from the potential of the previous step. The number of iterations depends only weakly on the grid size for a given problem; it depends on the geometry and the boundary conditions: 8 iterations reduce the relative residual to $10^{-10}$ in the tests of Section~\ref{sec:val-poisson}, and 6 to 7 iterations per step reach the default $10^{-8}$ in production runs (Section~\ref{sec:performance}). All grid passes of the solver are threaded with OpenMP.

\paragraph{Floating conductors} With conductors $k = 1,\dots,K$ the potential is written as
\begin{equation}
\phi = \phi_0 + \sum_{k=1}^{K} V_k\,\psi_k,
\end{equation}
where $\phi_0$ solves the Poisson equation with all conductors grounded and $\psi_k$ is the vacuum solution with conductor $k$ at \SI{1}{V} and all others grounded, computed once at start-up. The charge induced on conductor $i$ is measured with a conservative discrete Gauss law (the regular stencil flux out of the object nodes plus the cut-cell excess of the adjacent free nodes), which defines the capacitance matrix $C_{ik} = Q_i[\psi_k]$. Charge conservation, 
\begin{equation}
Q_i = Q_i^\mathrm{ind}[\phi_0] + \sum_k C_{ik} V_k + C_{\mathrm{ext},i} V_i,
\label{eq:charge}
\end{equation}
is solved each step for the potentials of the floating conductors, while biased conductors (fixed or linearly ramped in time) enter the right-hand side of Eq.~(\ref{eq:charge}): their potentials $V_k$ are prescribed, so their terms are known, and only the potentials of the floating conductors are unknowns. $Q_i$ accumulates the charge of absorbed and emitted particles and optional external currents; $C_{\mathrm{ext},i}$ is an optional capacitance to ground. Objects with the same \code{group} index form one conductor. This method, in the spirit of the capacitance-matrix techniques of~\cite{HockneyEastwood1988}, requires a single Poisson solve per step regardless of the number of conductors.

\paragraph{Electric field} $\vect{E}$ is obtained by central differences. At free nodes next to a surface the derivative of the quadratic through the boundary point, consistent with the Shortley--Weller stencil, is used, and $\vect{E}$ at object nodes bordering free space is extrapolated from the free neighbours, so that particles in cut cells see the correct near-surface field.

\paragraph{Test-particle mode} With \code{self\_consistent = false} the Poisson solve is skipped and particles move in the external fields only, which is used for orbit, swarm and collision tests.

\subsection{Magnetic fields}

A uniform field $\vect{B}_0$ can be combined with an arbitrary number of analytic sources: point dipoles, circular current loops, finite solenoids (sums of loops), magnetic mirrors (two coaxial loops) and infinite straight wires. The field of a loop of radius $a$ carrying current $I$ is evaluated with the exact off-axis expressions in terms of the complete elliptic integrals $K(k)$ and $E(k)$, $k^2 = 4a\rho/[(a+\rho)^2+z^2]$:
\begin{align}
B_z &= \frac{\mu_0 I}{2\pi\sqrt{(a+\rho)^2+z^2}}\left[K + \frac{a^2-\rho^2-z^2}{(a-\rho)^2+z^2}E\right],\\
B_\rho &= \frac{\mu_0 I\,z}{2\pi\rho\sqrt{(a+\rho)^2+z^2}}\left[-K + \frac{a^2+\rho^2+z^2}{(a-\rho)^2+z^2}E\right].
\end{align}
The total field is evaluated once on the grid nodes and interpolated to the particles with the same shape function as $\vect{E}$; points closer than half a cell to a singular source are evaluated at that distance.

\subsection{Objects and geometry}
\label{sec:objects}

\paragraph{Representation} Every object is a signed distance function (SDF), negative inside the object and positive outside, with its magnitude equal to the distance to the nearest surface. Analytic primitives (sphere, box with optional rounded edges, plate, cylinder, cone, torus, ellipsoid and half-space) use exact SDFs and can be translated, rotated and combined by constructive solid geometry (union, subtraction and intersection, as minimum and maximum of SDFs). Triangle meshes in STL format, the common export format of CAD software, are stored in a bounding-volume hierarchy that gives exact closest-point distances. Their inside--outside test uses the generalised winding number~\cite{Jacobson2013}, the sum of the solid angles subtended by
the triangles~\cite{vanOosterom1983} divided by $4\pi$, evaluated with the dipole far-field approximation on the hierarchy~\cite{Barill2018}; a point is inside if the winding number exceeds one half. Unlike ray parity, this test is robust to overlapping closed shells, small gaps and inconsistently oriented triangles, so assemblies exported as separate bodies can be used without Boolean clean-up. STL objects are placed with input keys for the file units, an anchor point (the CAD origin, the bounding-box centre or base, or the volume centroid), an optional rescaling and a rotation about the anchor. The tool \code{picsp\_post mesh import} reads a CAD file, reports its size, topology and probable units, and writes the corresponding \code{[[objects]]} block, a suggested \code{[grid]} and a preview of the object on the grid.

\paragraph{Surfaces} For surface diagnostics and emission each object surface is triangulated into panels by marching tetrahedra~\cite{Doi1991} on a refined sampling of the SDF. The iso-surface is extracted slightly outside the body and projected onto the zero level, so that sheets thinner than the sampling are captured. Absorbed particles are attributed to the nearest panel, and current densities are reported per panel, averaged over the panels of each grid cell.

\paragraph{Thin structures} Features thinner than a cell, such as solar panels and booms, are resolved exactly in the particle intersection test and as one-node-thick conductor sheets in the field solve.

\paragraph{Secondary emission} Secondary electron emission uses a constant yield or the Sternglass
law~\cite{Sternglass1954}
$\delta(E) = 7.4\,\delta_\mathrm{max}\,(E/E_\mathrm{max})\exp(-2\sqrt{E/E_\mathrm{max}})$ for incident electrons of energy $E$, where the maximum yield $\delta_\mathrm{max}$ (secondaries per incident electron) is reached at the energy $E_\mathrm{max}$; both are material parameters, and a constant yield for ion-induced emission.

\paragraph{Photoemission} Photoemission releases a current density $J_\mathrm{ph}\cos\vartheta$ from every panel whose normal makes an angle $\vartheta < 90^\circ$ with the direction to the sun and which is not shadowed; shadowing is determined by sphere tracing from the panel towards the sun through the whole scene. Emitted electrons can be assigned to a separate species.

\subsection{Outer boundaries}
\label{sec:outer}

Each face of the domain has a field condition (periodic, Dirichlet with a prescribed potential, or Neumann) and a particle condition: periodic, absorbing, specularly reflecting, or open. An open face absorbs outgoing particles and injects the ambient distribution of every injected species as described above.

\subsection{Collisions}

\paragraph{Monte Carlo collisions (MCC)} Collisions with a uniform, static or drifting Maxwellian neutral background use the null-collision method~\cite{Skullerud1968,Vahedi1995}. The maximum collision frequency $\nu_\mathrm{max} = n_g \max_g[g\,\sum_k\sigma_k(\tfrac12\mu g^2)]$ is found by sampling the total cross section at 4000 relative speeds up to the largest particle speed (plus a margin for the neutral thermal speed) and multiplying by 1.05, a margin that keeps $\nu_\mathrm{max}$ an upper bound of the collision frequency between the sampled speeds, as the null-collision method requires. A fraction $1 - \exp(-\nu_\mathrm{max}\Delta t)$ of the particles are candidates; for each, a neutral partner is drawn from the background, and process $k$ is selected with probability $n_g\sigma_k(E)g/\nu_\mathrm{max}$, the remainder being the null process. Elastic collisions scatter isotropically in the centre-of-mass frame; in charge exchange the ion takes the neutral's velocity; excitation removes the threshold energy before
isotropic scattering; ionisation removes the threshold energy, shares the remainder randomly
between the scattered primary and a new secondary electron and creates an ion with the neutral's velocity, both with the primary's weight. Cross sections are constant, a step at a threshold, the Lotz formula $\sigma = a\ln(E/I)/(EI)$~\cite{Lotz1967}, or tabulated.

\paragraph{Binary Coulomb collisions} Binary Coulomb collisions follow Takizuka and
Abe~\cite{TakizukaAbe1977}. Particles of each species are indexed by cell; within a cell,
particles of one species are paired after shuffling (an odd count forms one triplet whose three pairs collide with half the time step), and for two species the more numerous population is traversed once while partners are taken cyclically from the other. For a pair with relative speed $u$ and reduced mass $\mu$ the scattering angle follows from $\tan(\theta/2) = \delta$, where $\delta$ is normally distributed with variance
\begin{equation}
\langle\delta^2\rangle = \frac{q_a^2 q_b^2\, n \ln\Lambda\, \Delta t}{8\pi\varepsilon_0^2\mu^2 u^3},
\end{equation}
$n$ being the smaller of the two densities in the cell; the azimuth is uniform. Both velocities are updated about the centre of mass, which conserves momentum and energy exactly for equal weights. For unequal weights each particle of a pair is updated with probability $w_\mathrm{other}/\max(w_a,w_b)$~\cite{Nanbu1998}, which conserves them on average. The Coulomb logarithm is prescribed or computed from the reference plasma, and collisions can be performed every $N$ steps with time step $N\Delta t$.

\subsection{Parallelisation}

The domain is decomposed into a three-dimensional Cartesian grid of MPI ranks, chosen
automatically to minimise the halo surface or prescribed by the user. Fields carry two ghost
layers. Particles leaving a subdomain are exchanged with the face neighbours one axis at a time, which also handles diagonal moves without extra messages: a particle that leaves across an edge or a corner is passed on by the face neighbours in the following exchanges, so that each rank communicates only with its six face neighbours and not with all 26 neighbours, and the order of particles is preserved. Within a rank, OpenMP threads share the particle arrays with static schedules, thread-private deposition buffers and independent random-number streams. With one thread per rank a run is reproducible for a given number of ranks, and a restart from a checkpoint is bit-identical to an uninterrupted run; with several threads, OpenMP sum reductions can combine partial sums in a run-dependent order, which changes results at the round-off level ($\sim10^{-16}$ relative).

\subsection{Diagnostics and output}

Fields are written as parallel VTK image data (one piece per rank and a \code{.pvti} master), particles and object surfaces as parallel VTK PolyData, all with \code{.pvd} collections for time series~\cite{Schroeder2006}, so that a run can be opened directly in ParaView~\cite{Ahrens2005}. Field output contains the potential, charge density, electric field, the magnetic field when it varies, per-species density, mean velocity and temperature, the object index and the signed distance. Surface output contains the potential, sun incidence and the current density of every species, the emitted and the net current density per panel, averaged over the output interval. A history file records, per species, the number of particles, kinetic energy, temperatures (total and per axis) and mean velocity, and globally the field and total energy, conductor potentials and
charges, collected and emitted currents per object and species, wall losses, solver iterations, collision and ionisation counts and the wall-clock time. Trajectories of selected particles and checkpoints for restarts can also be written.

The Python package \code{picsp\_post} reads all output formats and provides history panels,
two-dimensional slices with field lines, phase-space and velocity-distribution plots, off-screen three-dimensional renderings with PyVista~\cite{Sullivan2019} and animations. Each of the sixteen example cases of the repository has an analysis script that produces its figures and compares the result with theory; the figures of Section~\ref{sec:validation} are produced by these scripts.

\subsection{Testing}

The repository contains a unit and verification test suite (Section~\ref{sec:validation}), run by \code{ctest} serially and on four MPI ranks, and Python tests for the CAD import tool. A continuous-integration pipeline builds the code with GCC and Clang with warnings
treated as errors, runs the test suite, a build with AddressSanitizer and
UndefinedBehaviorSanitizer, the example cases, and an installation test on seven Linux
distributions.

\section{Verification}
\label{sec:validation}

\picsp\ is verified at two levels. The test suite (\code{ctest}) checks individual components
against exact or analytic results; every test is run serially and on four MPI ranks. Sixteen
example cases check the physics of complete simulations against theory; each comes with its input
file and an analysis script that produces the figures shown here. The examples were run with
the refined settings of the figure script \code{examples/features/make\_paper\_figures.py}, which
reduces cell size and time step and increases the number of particles per cell relative to the quick
default inputs; the resolutions are given below. All numbers in this section were obtained with
version 3.0.0~\cite{PICSP3D_v300} (the input of the CubeSat example was revised after this release and is available in the repository); the test-suite values are for one rank and one thread, and results on four
ranks agree within the stated tolerances. Table~\ref{tab:examples} lists the
sixteen example cases, and Table~\ref{tab:summary} summarises the results.

\begin{table}[tbp]
\centering
\caption{\textbf{The sixteen example cases} in \code{examples/features/}, each with its input file and analysis script.}
\label{tab:examples}
\footnotesize
\begin{tabular}{@{}rll@{}}
\toprule
 & example & what is compared \\
\midrule
01 & Langmuir oscillation & frequency vs kinetic dispersion (Fig.~\ref{fig:langmuir}) \\
02 & two-stream instability & growth rate vs cold-beam theory (Figs.~\ref{fig:growth}, \ref{fig:twostream}) \\
03 & gyration, $\vect{E}\times\vect{B}$ drift & drift velocity $E/B$ (Fig.~\ref{fig:gyration}) \\
04 & magnetic mirror & retained fraction vs loss cone (Fig.~\ref{fig:mirror}) \\
05 & dipole trapping & bounce and drift motion (Fig.~\ref{fig:dipole}) \\
06 & velocity distributions & sampled vs analytic forms (Fig.~\ref{fig:samplers}) \\
07 & floating sphere & floating potential vs OML (Fig.~\ref{fig:sphere}) \\
08 & sphere wake & ion void and focusing (Fig.~\ref{fig:wake}) \\
09 & Langmuir probe & $I$--$V$ curve, fitted $T_e$ (Fig.~\ref{fig:probe}) \\
10 & secondary emission & charging and current balance (Fig.~\ref{fig:see}) \\
11 & photoemission & positive charging, shadowing (Figs.~\ref{fig:photo}, \ref{fig:shadow}) \\
12 & CubeSat in orbit & complete spacecraft case (Figs.~\ref{fig:cubesat}--\ref{fig:cubesat-charging}) \\
13 & ion mobility & drift velocity, half-Gaussian (Fig.~\ref{fig:mobility}) \\
14 & ionisation avalanche & swarm growth and energy distribution (Fig.~\ref{fig:avalanche}) \\
15 & Coulomb relaxation & rates vs Spitzer and NRL (Fig.~\ref{fig:coulomb}) \\
16 & CAD mesh import & placement and charging (Fig.~\ref{fig:cad}) \\
\bottomrule
\end{tabular}
\end{table}

\begin{table*}[t]
\centering
\caption{\textbf{Summary of the verification results.} Details are given in the subsections indicated; the reference values are analytic results or theory from the sources cited.}
\label{tab:summary}
\small
\begin{tabular}{@{}lll@{}}
\toprule
Test & \picsp & Reference \\
\midrule
Poisson, manufactured solutions (\ref{sec:val-poisson}) & order 2.00, 8 iterations & order 2 \\
Spherical capacitor, cut cells, $N=64$ & $C$ error $+0.08\%$ & \SI{20.7324}{pF} (exact) \\
Gyration frequency (\ref{sec:val-orbits}) & $\omega/\omega_c = 0.999967$ & $1 - (\omega_c\Delta t)^2/12$~\cite{BirdsallLangdon1991} \\
$\vect{E}\times\vect{B}$ drift & $0.99755\,E/B$ & $E/B$ \\
Loop field vs Biot--Savart (\ref{sec:val-magnetic}) & max.\ relative difference $1.1\times10^{-13}$ & -- \\
Mirror trapped fraction & 0.843 & 0.839 (loss cone~\cite{Chen2016}) \\
Langmuir frequency, $k\lD = 0.39$ (\ref{sec:val-waves}) & $1.274\,\wpe$ & $1.276\,\wpe$ (kinetic~\cite{FriedConte1961}) \\
Two-stream growth rate & $0.489\,\omega_b$ & $0.500\,\omega_b$~\cite{BirdsallLangdon1991} \\
Floating sphere, $R = \lD/2$ (\ref{sec:val-charging}) & \SI{-1.425}{V} & \SI{-1.419}{V} (OML theory~\cite{MottSmith1926}) \\
Langmuir probe electron temperature & \SI{2.08}{eV} & \SI{2.0}{eV} (input) \\
MCC momentum relaxation (\ref{sec:val-collisions}) & 0.3673 (elastic), 0.3653 (CX) & $e^{-1} = 0.3679$ \\
Ion mobility drift velocity & \SI{1019}{m/s} & \SI{1012}{m/s}~\cite{Czarnetzki2013} \\
Ionisation rate coefficient & ratio 0.988 & 1 \\
Coulomb e--e / e--i relaxation rate & 0.953 / 0.933 of Spitzer & 1~\cite{Spitzer1962,NRL2019} \\
STL inside test, 20\,000 points (\ref{sec:val-geometry}) & 0 errors & -- \\
\bottomrule
\end{tabular}
\end{table*}

\subsection{Poisson solver and embedded boundaries}
\label{sec:val-poisson}

The field solver is checked in two steps. Manufactured solutions test the discretisation and
the multigrid solver without objects; the spherical capacitor then adds an embedded object whose
exact solution is known, so that the error of the boundary treatment can be measured on its own.

\paragraph{Manufactured solutions} In this method an analytic potential $\phi$ is chosen, the charge density $\rho = -\varepsilon_0\nabla^2\phi$ that produces it is computed and given to the solver, and the numerical solution is compared with $\phi$. A smooth potential is prescribed on a cubic grid with
Dirichlet, fully periodic and Neumann boundaries, and the error of the discrete solution is
measured on $32^3$ and $64^3$ grids (Table~\ref{tab:poisson}). The error decreases by a factor of
four in all three cases (order 2.00; for an error $e_N$ on $N^3$ cells the observed order is $\log_2(e_{N}/e_{2N})$), and the multigrid-preconditioned conjugate-gradient (CG) solver needs 8 iterations
to reduce the relative residual to $10^{-10}$ on both grids. These are three-dimensional problems on $32^3$ and $64^3$ cells. The number of iterations is not universal: it depends on the geometry, the boundary conditions and the grid a problem requires, and production runs need 6 to 7 iterations per step to the default tolerance of $10^{-8}$ (Section~\ref{sec:performance}). What multigrid preconditioning provides is that, for a given problem, the count stays nearly constant as the grid is refined, as here from $32^3$ to $64^3$ cells.

\begin{table}[t]
\centering
\caption{\textbf{Poisson solver on manufactured solutions.} Maximum error, observed order and multigrid-preconditioned conjugate-gradient (MG-PCG)
iterations to a relative residual of $10^{-10}$.}
\label{tab:poisson}
\small
\begin{tabular}{@{}lcccc@{}}
\toprule
Boundaries & error, $N=32$ & error, $N=64$ & order & iterations \\
\midrule
Dirichlet & \num{8.04e-4} & \num{2.01e-4} & 2.00 & 8, 8 \\
Periodic  & \num{4.83e-3} & \num{1.21e-3} & 2.00 & 8, 8 \\
Neumann   & \num{8.04e-4} & \num{2.01e-4} & 2.00 & 8, 8 \\
\bottomrule
\end{tabular}
\end{table}

\paragraph{Spherical capacitor} This is the simplest closed geometry with a curved conductor and an exact solution. An inner sphere of radius $R_1 = \SI{0.13}{m}$ at \SI{1}{V} is placed in a
grounded spherical cavity of radius $R_2 = \SI{0.43}{m}$, built by subtracting a sphere from a box (CSG),
in a cubic domain of side \SI{1}{m}. The capacitance computed from the induced charge (Section~\ref{sec:solver}) is
compared with $C = 4\pi\varepsilon_0/(1/R_1 - 1/R_2) = \SI{20.7324}{pF}$, and the potential between
the spheres with the exact solution (Table~\ref{tab:spheres}). With a staircase representation, in which the object is the set of grid nodes inside it and the surface is moved to the nearest nodes, the
capacitance error is $-9.9\%$ on $32^3$ and $-4.6\%$ on $64^3$ cells: halving the cell size halves the error ($9.88/4.64 = 2.1$), which is first-order convergence.
With Shortley--Weller cut cells it is $+0.40\%$ and $+0.08\%$, and the maximum difference between the computed and the exact potential between the spheres falls from $1.00\times10^{-2}$ to $1.23\times10^{-3}$, a factor of 8.1, i.e.\ it converges with order 3.02.

\begin{table}[t]
\centering
\caption{\textbf{Spherical capacitor.} Capacitance error and maximum potential error between the spheres
for staircase and cut-cell boundaries.}
\label{tab:spheres}
\small
\begin{tabular}{@{}lcccc@{}}
\toprule
 & \multicolumn{2}{c}{staircase} & \multicolumn{2}{c}{cut cells} \\
\cmidrule(lr){2-3}\cmidrule(l){4-5}
$N$ & $\Delta C/C$ & $\max|\Delta\phi|$ & $\Delta C/C$ & $\max|\Delta\phi|$ \\
\midrule
32 & $-9.88\%$ & \num{8.2e-2} & $+0.40\%$ & \num{1.00e-2} \\
64 & $-4.64\%$ & \num{3.8e-2} & $+0.08\%$ & \num{1.23e-3} \\
\bottomrule
\end{tabular}
\end{table}

\subsection{Particle motion}
\label{sec:val-orbits}

\paragraph{Gyration} An electron with speed \SI{2e5}{m/s} gyrates in a uniform magnetic field of
\SI{1}{mT} with $\omega_c\Delta t = 0.02$, i.e.\ the gyration angle per time step, which sets how well the orbit is resolved (here about 300 steps per gyration). The speed is conserved to better than $10^{-10}$, the
orbit radius stays within $\pm1\%$ of the Larmor radius, and the measured frequency is
$\omega/\omega_c = 0.999967$, equal to the known phase error of the Boris rotation,
$1-(\omega_c\Delta t)^2/12 = 0.999967$.

\begin{figure*}[tp]
\centering
\includegraphics{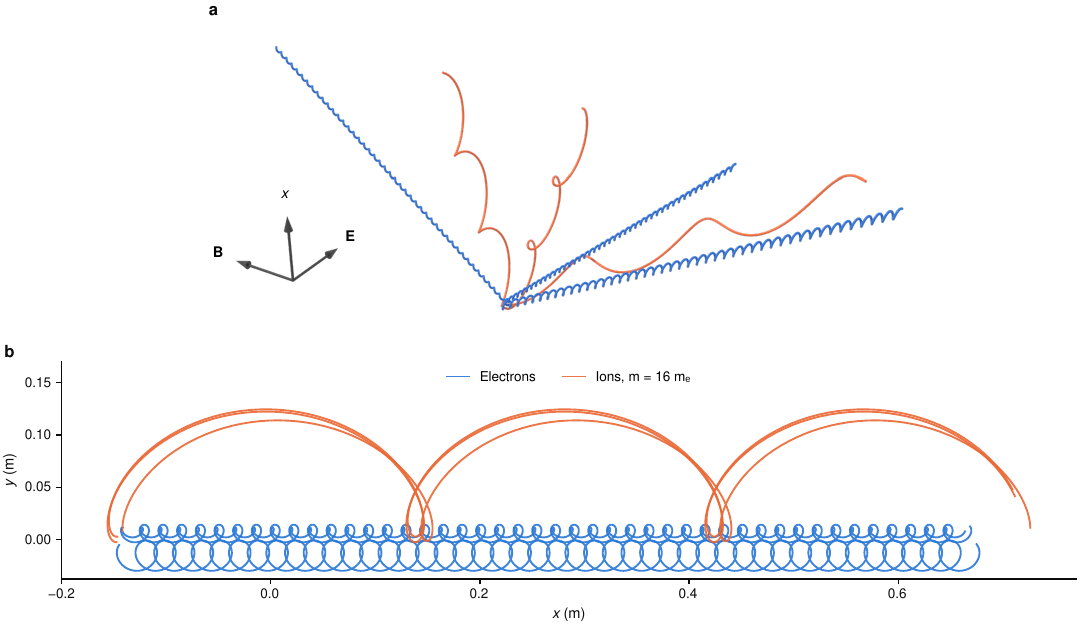}
\caption{\textbf{Gyration and $\vect{E}\times\vect{B}$ drift (example 03).} \textbf{a}, Helical orbits of electrons (blue) and positive particles with $m = 16\,m_e$ (orange) in uniform crossed fields; both drift along $x$ with $E/B$. \textbf{b}, Projection perpendicular to $\vect{B}$, with $\vect{E}$ along $+y$: the two species gyrate in opposite directions with different Larmor radii and drift together.}
\label{fig:gyration}
\end{figure*}

\paragraph{$\vect{E}\times\vect{B}$ drift} With crossed uniform electric and magnetic fields the guiding centre drifts at
$0.99755\,E/B$ ($-0.25\%$) while the particle crosses MPI subdomain and periodic boundaries. The particle starts at rest, so its position along the drift is $x = (E/B)[t - \sin(\omega_c t)/\omega_c]$; the mean velocity is measured over 1260 steps, slightly more than ten gyro-periods (1256.6 steps), and the incomplete gyration in this window makes it smaller than $E/B$ by $\sin(\omega_c t)/(\omega_c t)$, which predicts 0.9973. The deficit is therefore a property of the measurement, not of the push, which reproduces the drift exactly.
Figure~\ref{fig:gyration} shows the corresponding example: electrons and positive particles with
16 electron masses (a reduced ion mass, so that both orbits are visible on the same scale) gyrate in opposite directions with different Larmor radii and drift together at
$E/B = \SI{1e5}{m/s}$, which the analysis recovers to within $0.1\%$ for the electrons and $3\%$
for the heavier particles, whose drift is averaged over fewer gyro-periods.

\paragraph{Walls} A particle crossing a box with a reflecting and an absorbing wall is absorbed
after 90 steps, the exact time of flight: it starts \SI{0.8}{m} from the reflecting wall, moving towards it at \SI{2e7}{m/s}, and after reflection crosses the \SI{1}{m} box to the absorbing wall, \SI{1.8}{m} in \SI{90}{ns} with $\Delta t = \SI{1}{ns}$.

\subsection{Magnetic fields}
\label{sec:val-magnetic}

The field of a current loop computed from the elliptic-integral expressions agrees with direct
Biot--Savart quadrature to a relative difference of $1.1\times10^{-13}$, and the dipole field is
exact. In a magnetic mirror formed by two coaxial loops, a test electron with a pitch angle outside
the loss cone ($32.6^\circ$) conserves its magnetic moment $\mu = m \upsilon_\perp^2/2B$ to within
$0.33\%$ along its orbit and is reflected at $z = \SI{0.257}{m}$, the position predicted from
$\mu$ conservation; a particle inside the loss cone escapes.

\begin{figure*}[tp]
\centering
\includegraphics{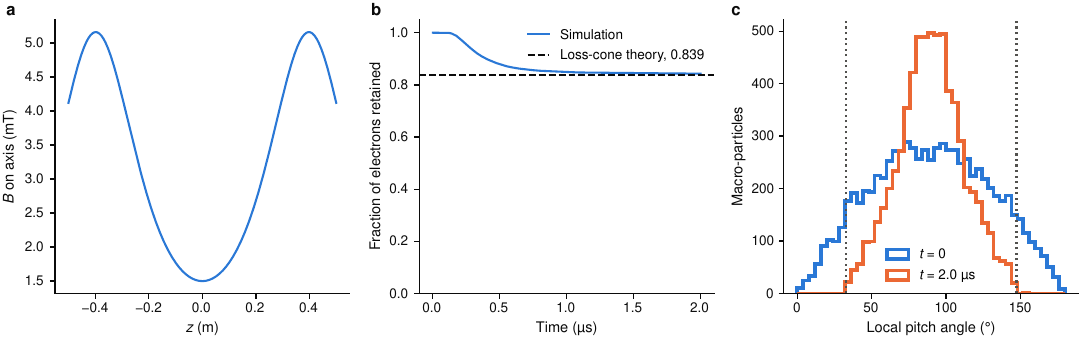}
\caption{\textbf{Electrons in a magnetic mirror formed by two current loops (example 04).} \textbf{a}, Field on the axis; mirror ratio $R_m = B_\mathrm{max}/B_\mathrm{min} = 3.45$. \textbf{b}, Fraction of electrons retained in the bottle, which settles at the loss-cone value. \textbf{c}, Pitch-angle distribution at the start and after \SI{2}{\micro s}: the loss cone ($\alpha_\mathrm{lc} = 32.6^\circ$, dotted) empties.}
\label{fig:mirror}
\end{figure*}

For a population of electrons, particles with an isotropic \SI{10}{eV} Maxwellian are loaded near the centre of
a bottle with mirror ratio $R_m = B_\mathrm{max}/B_\mathrm{min} = 3.45$ and absorbing ends
(Fig.~\ref{fig:mirror}). Particles inside the loss cone leave within a few bounce times; the
retained fraction is 0.843, compared with 0.839 for an isotropic distribution, the loss-cone fraction $\sqrt{1 - B/B_\mathrm{max}}$~\cite{Chen2016} averaged over the region in which the electrons are loaded ($B$ is the local field; at the midplane the fraction is $\sqrt{1 - 1/R_m} = 0.843$),
and the pitch-angle distribution develops an empty loss cone.

\begin{figure}[tbp]
\centering
\includegraphics{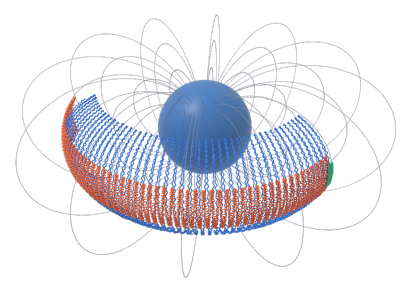}\\[2pt]\includegraphics{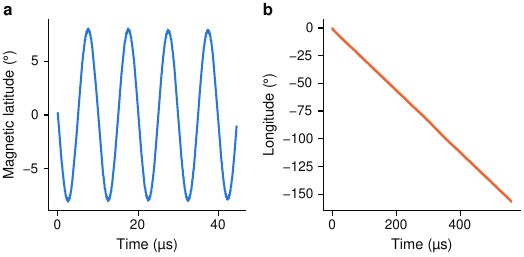}
\caption{\textbf{Protons trapped in a dipole field (example 05).} Top, trajectories around the dipole with field lines. \textbf{a}, Bounce between mirror points at $\pm8^\circ$ magnetic latitude (first bounces). \textbf{b}, Azimuthal gradient--curvature drift at a constant rate.}
\label{fig:dipole}
\end{figure}

In a dipole field whose strength is chosen so that the Larmor radius of an energetic proton is a few per cent of the
field-line radius, the three periodic motions of trapped particles are reproduced
(Fig.~\ref{fig:dipole}): gyration, bounce between mirror points at $\pm8^\circ$ magnetic latitude
and an azimuthal gradient--curvature drift at a constant rate of about $160^\circ$ in
\SI{560}{\micro s}, with no secular change of the mirror latitude.

\subsection{Velocity distributions}
\label{sec:val-samplers}

\begin{figure*}[tp]
\centering
\includegraphics{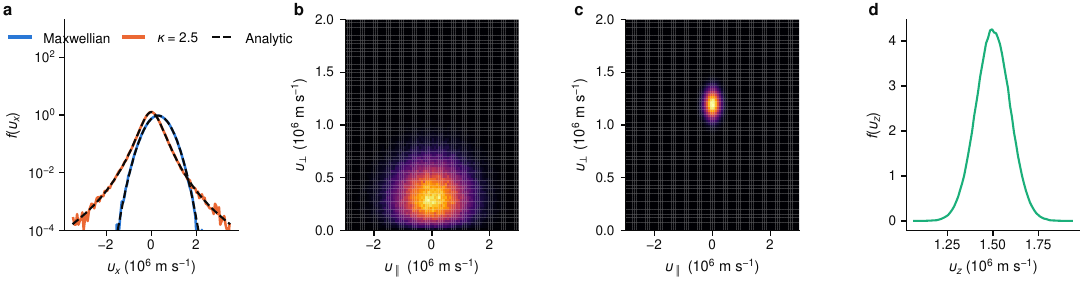}
\caption{\textbf{Velocity distributions sampled by the code (example 06).} \textbf{a}, Maxwellian and kappa ($\kappa = 2.5$) distributions compared with the analytic forms (dashed). \textbf{b}, Bi-Maxwellian with $T_\parallel = \SI{4}{eV}$ and $T_\perp = \SI{0.5}{eV}$. \textbf{c}, Ring distribution. \textbf{d}, Cold beam (\SI{1.5e6}{m/s}, \SI{0.05}{eV}).}
\label{fig:samplers}
\end{figure*}

The velocity samplers are checked by their moments over $4\times10^5$ samples. The Maxwellian
gives $\langle \upsilon_x^2\rangle$ within $1\%$ of $T/m$ and a kurtosis $\langle \upsilon_x^4\rangle/\langle \upsilon_x^2\rangle^2$, which measures the weight of the tails, of 3.004 (exact: 3 for a Gaussian); the kappa
distribution~\cite{Livadiotis2013} with $\kappa = 4$ has a kurtosis of 5.145 against the exact $3 + 6/(\nu - 4) = 5$ for
$\nu = 2\kappa - 1$ (one velocity component of a kappa distribution follows a Student $t$ distribution with $\nu$ degrees of freedom), consistent with the slow convergence of fourth moments of heavy-tailed
distributions; and the bi-Maxwellian reproduces both temperatures within $2\%$.
Figure~\ref{fig:samplers} shows the sampled distributions in a complete simulation (example 06).

\subsection{Plasma waves and instabilities}
\label{sec:val-waves}

\begin{figure*}[tp]
\centering
\includegraphics{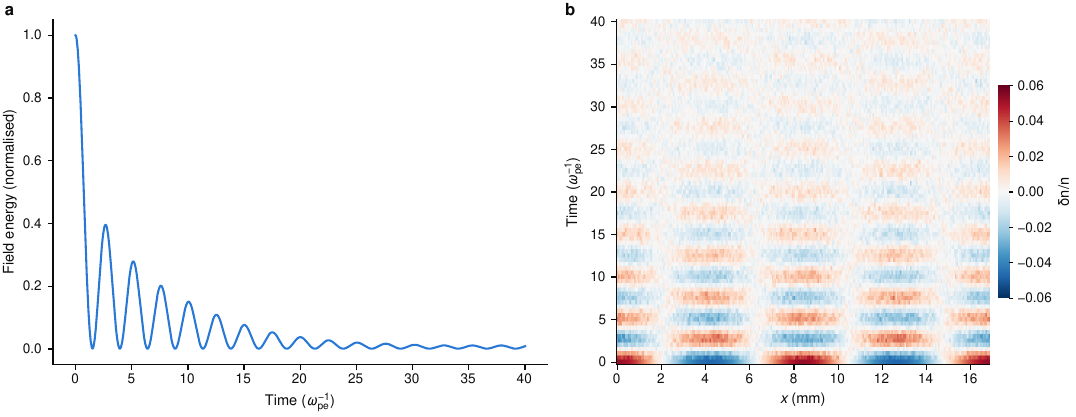}
\caption{\textbf{Langmuir oscillation (example 01).} \textbf{a}, Field energy, normalised to its maximum, oscillating at twice the wave frequency, $\omega = 1.274\,\wpe$, against $1.276\,\wpe$ from kinetic theory at $k\lD = 0.39$; the decay is Landau damping. \textbf{b}, Electron density perturbation $\delta n/n$ in space and time.}
\label{fig:langmuir}
\end{figure*}

\paragraph{Langmuir oscillation} A warm electron plasma ($T_e = \SI{0.5}{eV}$) over an immobile
ion background is perturbed by a $5\%$ density modulation with $k\lD = 0.393$ in a periodic box
with $\Delta x = \lD/8$ ($256\times16\times16$ cells), quiet-start loading and
$\wpe\Delta t = 0.025$ (Fig.~\ref{fig:langmuir}). The oscillation frequency measured from the field
energy is $1.2736\,\wpe$. The real part of the root of the kinetic dispersion relation, computed
with the plasma dispersion function~\cite{FriedConte1961}, is $1.2756\,\wpe$ ($0.16\%$
difference); with the quick default input ($\Delta x = \lD/2$, $\wpe\Delta t = 0.05$) the
difference is $1.5\%$. The Bohm--Gross estimate~\cite{BohmGross1949}
$\omega^2 = \wpe^2 + 3k^2 \upsilon_\mathrm{th}^2$ gives $1.209\,\wpe$ at this wavenumber.

\begin{figure}[tbp]
\centering
\includegraphics{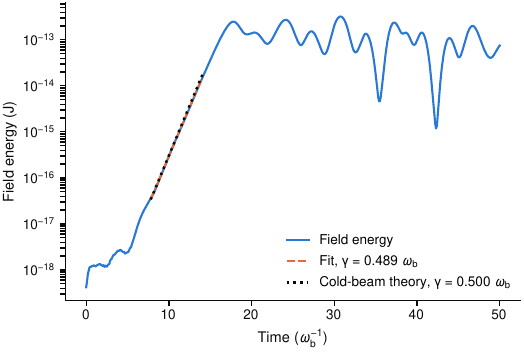}
\caption{\textbf{Two-stream instability: linear growth (example 02).} Field energy with the fitted
growth rate (dashed) and the cold-beam growth rate (dotted).}
\label{fig:growth}
\end{figure}

\begin{figure*}[tp]
\centering
\includegraphics{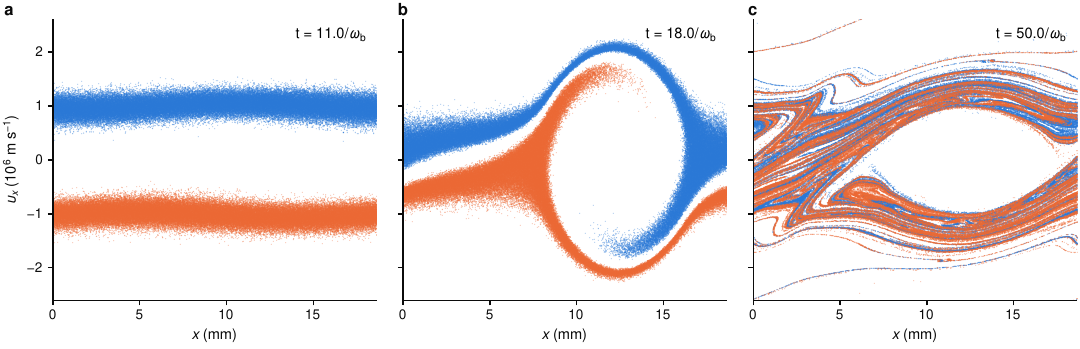}
\caption{\textbf{Two-stream instability: electron phase space (example 02).} \textbf{a}, Linear growth; \textbf{b}, saturation by particle trapping; \textbf{c}, late time, with merged phase-space vortices. The two beams are shown in different colours.}
\label{fig:twostream}
\end{figure*}

\paragraph{Two-stream instability} Two cold counter-streaming electron beams ($\upsilon_0 = \pm\SI{1e6}{m/s}$,
$T = \SI{0.1}{eV}$, each with plasma frequency $\omega_b$) over a neutralising ion background are
seeded with a small perturbation of the fundamental box mode, $k\upsilon_0/\omega_b = 0.847$. The cold-beam
dispersion relation $1 = \omega_b^2/(\omega - k\upsilon_0)^2 + \omega_b^2/(\omega + k\upsilon_0)^2$ gives for this
mode the growth rate $\gamma = 0.4997\,\omega_b$, practically the maximum $\omega_b/2$ reached at
$k\upsilon_0/\omega_b = \sqrt{3}/2$. With 256 cells along the beams, $\omega_b\Delta t = 0.025$ and 256
particles per cell for each of the two beams, the measured linear growth rate is $0.489\,\omega_b$, $2\%$ below the
cold-beam value (Fig.~\ref{fig:growth}). The instability saturates by particle trapping and forms
the characteristic phase-space vortices (Fig.~\ref{fig:twostream}).

\subsection{Object charging and current collection}
\label{sec:val-charging}

\begin{figure*}[tp]
\centering
\includegraphics[width=\textwidth]{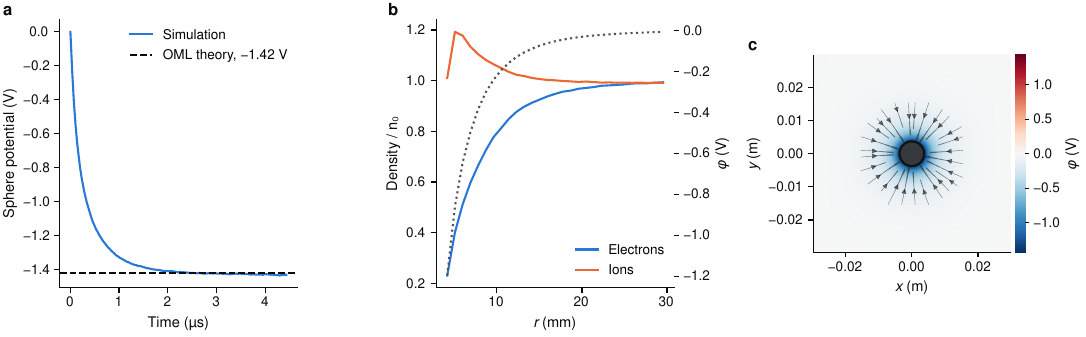}
\caption{\textbf{Floating sphere with $R = \lD/2$ (example 07).} \textbf{a}, Charging to the floating potential, compared with OML theory (dashed). \textbf{b}, Radial sheath structure: electron and ion densities and the potential (dotted, right axis). \textbf{c}, Potential and electric field lines in the plane $z = 0$.}
\label{fig:sphere}
\end{figure*}

\paragraph{Floating sphere} A conducting sphere of radius $R = \lD/2$ floats in a Maxwellian
plasma with $T_e = T_i = \SI{1}{eV}$ and a reduced ion mass $m_i = 100\,m_e$, on an $80^3$ grid
with $\Delta x = 0.1\lD$, 32 particles per cell and species, $\wpe\Delta t = 0.05$ and open
boundaries. For $R \ll \lD$ the orbit-motion-limited (OML) theory~\cite{MottSmith1926} applies,
and equating the electron and ion currents gives $V_f = \SI{-1.419}{V}$. The simulated sphere
charges to $\SI{-1.425}{V}$ within about \SI{1.5}{\micro s} (Fig.~\ref{fig:sphere}), $0.4\%$ from
OML. On a coarser grid with $\Delta x = 0.2\lD$, where the radius spans only 2.5 cells, the
floating potential is \SI{-1.51}{V}; the difference comes mainly from the under-resolved
object and disappears when the sphere is resolved. The OML current balance in the analysis holds for any $T_i/T_e$, and unequal temperatures are set in the input; equal temperatures were chosen here because the sheath is then thickest relative to $R$, the regime in which OML is most accurate.

\begin{figure*}[tp]
\centering
\includegraphics{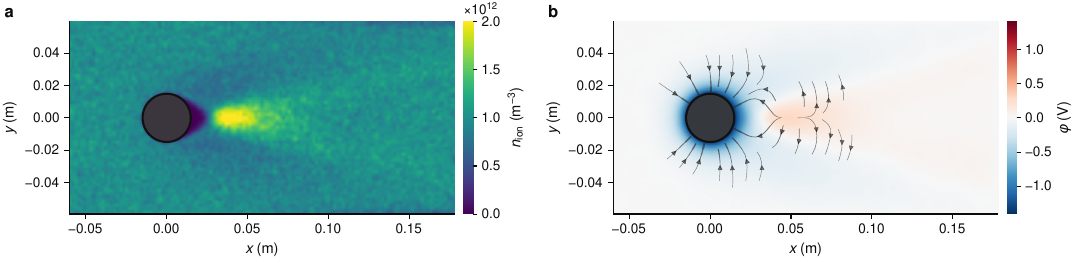}
\caption{\textbf{Wake behind a floating sphere in a flow at three times the ion sound speed (example 08).} \textbf{a}, Ion density: the ion void behind the sphere and the focusing region on the axis. \textbf{b}, Potential with field lines. The flow is along $+x$.}
\label{fig:wake}
\end{figure*}

\paragraph{Wake behind a sphere} Ions with $T_i = \SI{0.1}{eV}$ stream at three times the ion sound
speed past a floating sphere of radius $2\lD$ ($T_e = \SI{1}{eV}$, $m_i = 100\,m_e$,
$128\times64\times64$ cells with $\Delta x = \lD/4$). The open boundaries inject the one-sided flux
of the drifting Maxwellian. An ion void forms directly behind the sphere, followed by an
ion-focusing region on the axis with about twice the ambient ion density and a weakly positive
potential (Fig.~\ref{fig:wake}), the structure known from mesothermal wakes behind bodies in
flowing plasmas.

\begin{figure*}[tp]
\centering
\includegraphics{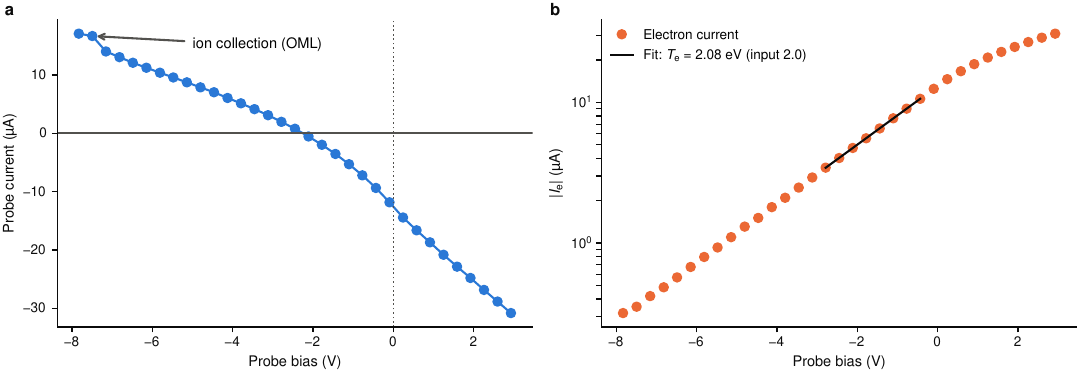}
\caption{\textbf{Swept Langmuir probe (example 09).} \textbf{a}, Current--voltage characteristic (positive current: ions collected). \textbf{b}, Exponential electron-retardation region with the fitted electron temperature.}
\label{fig:probe}
\end{figure*}

\paragraph{Langmuir probe} A spherical probe in a plasma with $T_e = \SI{2}{eV}$ is swept
linearly from \SI{-8}{V} to \SI{+3}{V} relative to the grounded boundary
(Fig.~\ref{fig:probe}). The characteristic shows ion collection, which grows with bias as expected
for a probe smaller than the sheath, a floating potential of \SI{-2.11}{V}, and an exponential
electron-retardation region whose slope gives $T_e = \SI{2.08}{eV}$ for the input \SI{2.0}{eV}
($64^3$ cells with $\Delta x = 0.15\lD$, 16 particles per cell and species).

\begin{figure*}[tp]
\centering
\includegraphics[width=\textwidth]{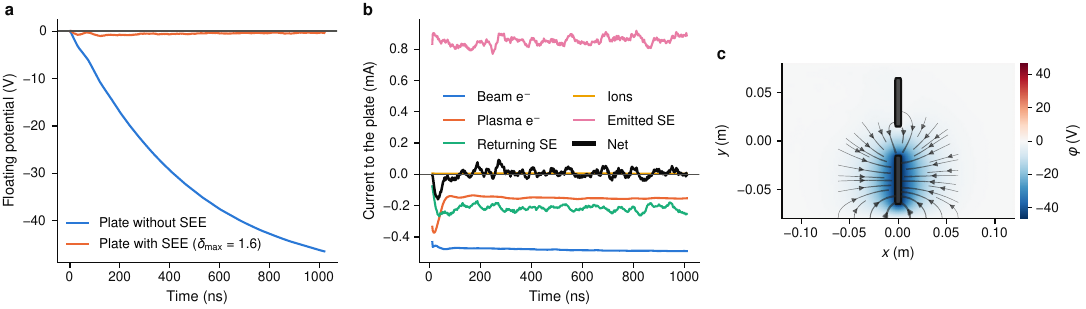}
\caption{\textbf{Secondary electron emission (example 10).} \textbf{a}, Charging of two isolated plates in a \SI{100}{eV} electron beam, without emission and with $\delta_\mathrm{max} = 1.6$. \textbf{b}, Current balance of the emitting plate. \textbf{c}, Potential with field lines; the beam enters from the left.}
\label{fig:see}
\end{figure*}

\paragraph{Secondary electron emission} (SEE) Two identical isolated plates are placed in a plasma
($T_e = \SI{2}{eV}$) crossed by a \SI{100}{eV} electron beam (Fig.~\ref{fig:see}). Secondary
emission follows the Sternglass yield law~\cite{Sternglass1954}. The plate without emission keeps
charging to repel the beam and reaches \SI{-46}{V} after \SI{1}{\micro s}. On the plate with
$\delta_\mathrm{max} = 1.6$ (the maximum yield of the Sternglass law, Section~\ref{sec:objects}, at $E_\mathrm{max} = \SI{100}{eV}$; a value above one, as for many oxidised metal and dielectric surfaces~\cite{Lai2011}, chosen so that emission can exceed collection) the emitted secondaries outnumber the collected beam electrons, part of
them return, and the plate floats at \SI{-0.35}{V}, close to the plasma potential. Averaged over the
second half of the run, the plate collects \SI{0.49}{mA} of beam electrons, \SI{0.15}{mA} of plasma
electrons and \SI{0.22}{mA} of returning secondaries and emits \SI{0.86}{mA}; the net current
($\SI{0.007}{mA}$) vanishes within the noise.

\begin{figure}[tbp]
\centering
\includegraphics{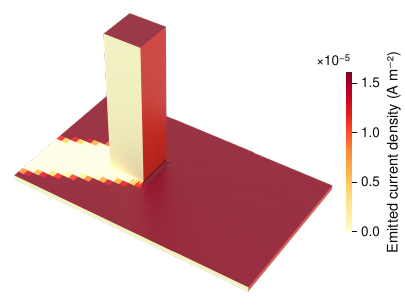}
\caption{\textbf{Self-shadowing (example 11).} Emitted photoelectron current density on the
surfaces; the mast shades part of the panel, which emits nothing.}
\label{fig:shadow}
\end{figure}

\begin{figure*}[tp]
\centering
\includegraphics{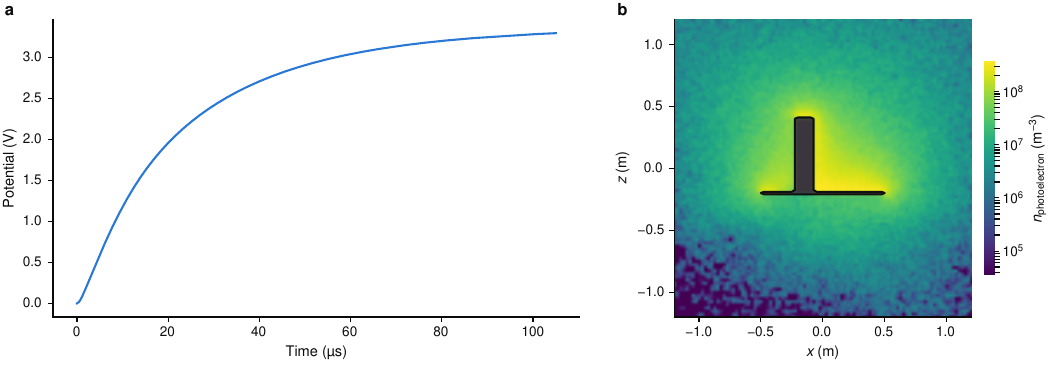}
\caption{\textbf{Photoemission (example 11).} \textbf{a}, Positive charging of a sunlit panel with a mast. \textbf{b}, Photoelectron density in a side view (logarithmic scale).}
\label{fig:photo}
\end{figure*}

\paragraph{Photoemission and shadowing} A panel with a mast, electrically connected, is illuminated
in a tenuous plasma ($n = \SI{2e7}{m^{-3}}$, $T_e = \SI{5}{eV}$) with a photoemission current
density of \SI{20}{\micro A/m^2} (Fig.~\ref{fig:photo}). The object charges positive until most
photoelectrons return, reaching \SI{+3.3}{V} after \SI{105}{\micro s}, and the low-energy
photoelectrons form a cloud on the sunlit side. Surface elements in the shadow of the mast, found by
sphere tracing towards the sun, emit no photoelectrons (Fig.~\ref{fig:shadow}).

\subsection{Collisions}
\label{sec:val-collisions}

\paragraph{Monte Carlo collisions} A cold electron beam in a heavy neutral gas with a constant
elastic cross section, and a cold ion beam with resonant charge exchange, lose their mean momentum
as $\exp(-\nu t)$ with the collision frequency $\nu = n_g\sigma \upsilon_0$. After $\nu t = 1$ the remaining fraction is 0.3673
(elastic) and 0.3653 (charge exchange), against $e^{-1} = 0.3679$. The differences, 0.06\% and 0.26\% of the initial beam momentum, are statistical: with $32\,768$ particles the binomial standard deviation of the surviving fraction is $\sqrt{e^{-1}(1-e^{-1})/N} = 0.27\%$.

\begin{figure*}[tp]
\centering
\includegraphics{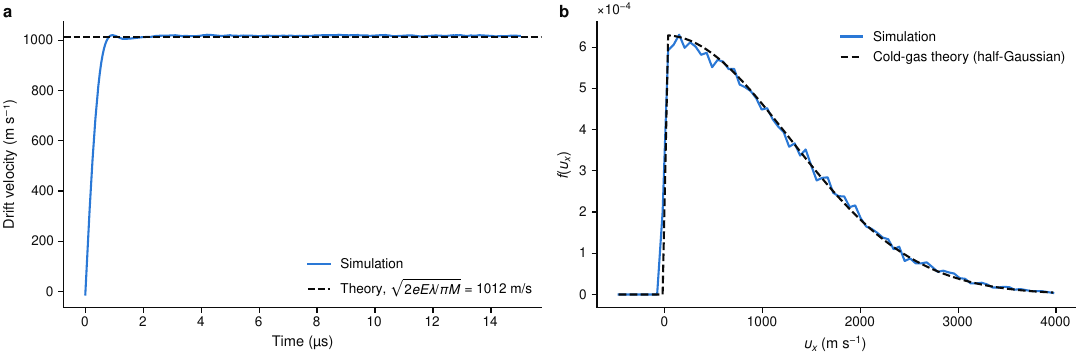}
\caption{\textbf{Ar$^+$ ions in argon with charge exchange (example 13), $E = \SI{1}{kV/m}$, $\lambda = \SI{0.67}{mm}$.} \textbf{a}, Drift velocity compared with $\upsilon_d = \sqrt{2eE\lambda/(\pi M)}$ (dashed). \textbf{b}, Velocity distribution along the field compared with the half-Gaussian of a cold gas (dashed).}
\label{fig:mobility}
\end{figure*}

\paragraph{Ion mobility} Ar$^+$ ions drift in a uniform field of \SI{1}{kV/m} through cold argon
with a constant charge-exchange cross section of \SI{5e-19}{m^2}, i.e.\ a constant mean free path
$\lambda = 1/(n_g\sigma)$ ($n_g = \SI{3e21}{m^{-3}}$, about \SI{12}{Pa} at room temperature, gives $\lambda = \SI{0.67}{mm}$) (Fig.~\ref{fig:mobility}). In a cold gas every charge exchange leaves the
ion at rest; it then accelerates uniformly, $\mathrm{d}\upsilon/\mathrm{d}t = eE/M$, and survives a distance
$s = M\upsilon^2/(2eE)$ with probability $\exp(-s/\lambda)$. The steady distribution along the field is
therefore the half-Gaussian $f(\upsilon) \propto \exp[-M\upsilon^2/(2eE\lambda)]$ for $\upsilon > 0$ and $f = 0$ for $\upsilon < 0$: the positive half of a Gaussian centred at zero, since ions start at rest and are only accelerated along $\vect{E}$, with the drift
velocity
\begin{equation}
\upsilon_d = \sqrt{\frac{2eE\lambda}{\pi M}},
\label{eq:mobility}
\end{equation}
which corresponds to the charge-exchange friction force $(\pi/2)M\upsilon_d^2/\lambda$ used in collisional
sheath models and exact in a homogeneous field~\cite{Czarnetzki2013}. The simulation gives a drift velocity of
\SI{1019}{m/s} against \SI{1012}{m/s} from Eq.~(\ref{eq:mobility}) ($0.6\%$), and the distribution agrees with the
half-Gaussian.

\paragraph{Ionisation} Electrons with a \SI{10}{eV} Maxwellian distribution in a neutral gas with
a step ionisation cross section ($\sigma = \SI{1e-20}{m^2}$ above \SI{15}{eV} and zero below this threshold) create 1008 ions in
the test interval, against 1020 expected from the analytic rate coefficient
$k = \sigma\sqrt{8T/\pi m_e}\,(1 + E_i/T)\,e^{-E_i/T}$, the average of $\sigma \upsilon$ over a Maxwellian for a step cross section~\cite{LiebermanLichtenberg2005} (ratio 0.988); every ionisation creates
exactly one secondary electron.

\begin{figure*}[tp]
\centering
\includegraphics{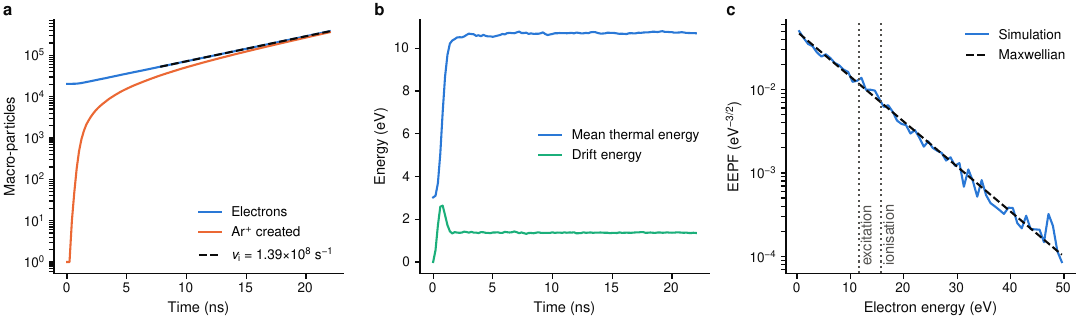}
\caption{\textbf{Townsend avalanche in argon at $E/N = \SI{150}{Td}$ (example 14).} \textbf{a}, Exponential growth of the electrons and of the created Ar$^+$ ions. \textbf{b}, Mean thermal and drift energy: the swarm relaxes to a steady state within \SI{2}{ns}. \textbf{c}, Electron energy probability function with the excitation and ionisation thresholds (dotted).}
\label{fig:avalanche}
\end{figure*}

In a complete simulation with energy-dependent cross sections (example 14), an electron swarm in
argon, in a small periodic three-dimensional box with a uniform field and without self-consistent fields (a spatially homogeneous swarm), at a reduced field $E/N = \SI{150}{Td}$, with elastic scattering, excitation and ionisation
(Lotz cross section), reaches a steady mean energy of about \SI{10.7}{eV} within \SI{2}{ns} and then
multiplies exponentially with an ionisation frequency of $\nu_i = \SI{1.39e8}{s^{-1}}$
(Fig.~\ref{fig:avalanche}). Every ionisation creates one Ar$^+$ ion and one secondary electron, and
the electron energy probability function shows the depletion of the tail above the excitation and
ionisation thresholds.

\begin{figure*}[tp]
\centering
\includegraphics{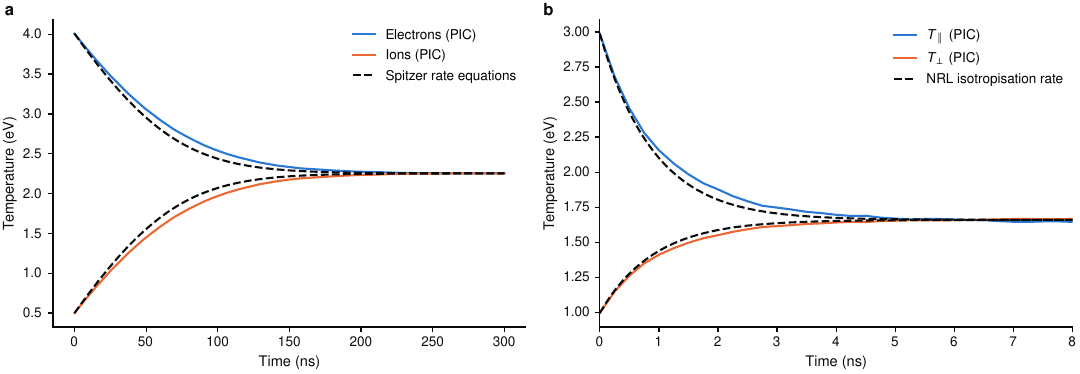}
\caption{\textbf{Coulomb collisions (example 15).} \textbf{a}, Electron--ion temperature relaxation ($m_i = 100\,m_e$) compared with the Spitzer rate equations (dashed). \textbf{b}, Isotropisation of an anisotropic electron population by e--e collisions compared with the NRL anisotropy relaxation rate (dashed).}
\label{fig:coulomb}
\end{figure*}

\paragraph{Coulomb collisions} Two electron populations at \SI{2}{eV} and \SI{1}{eV}, and
electrons and ions (with $m_i = 25\,m_e$) at different temperatures (\SI{2}{eV} and \SI{0.5}{eV}), relax towards a common
temperature, \SI{1.5}{eV} and \SI{1.25}{eV} respectively for the equal densities used. The initial relaxation rates, measured while the populations are still close to
Maxwellian, are 0.953 (e--e) and 0.933 (e--i) of the Spitzer rates~\cite{Spitzer1962,NRL2019}; the
total kinetic energy is conserved to $1.1\times10^{-15}$. Rates a few per cent below the Spitzer
value at practical time steps are a known property of the binary collision method~\cite{Wang2008}.
Figure~\ref{fig:coulomb} shows complete relaxations (example 15): electron--ion equilibration with
$m_i = 100\,m_e$ compared with the Spitzer rate equations, and the isotropisation of a
bi-Maxwellian electron population compared with the anisotropy relaxation rate of the NRL
formulary~\cite{NRL2019}.

\subsection{Geometry and a spacecraft application}
\label{sec:val-geometry}

\begin{figure*}[tp]
\centering
\includegraphics{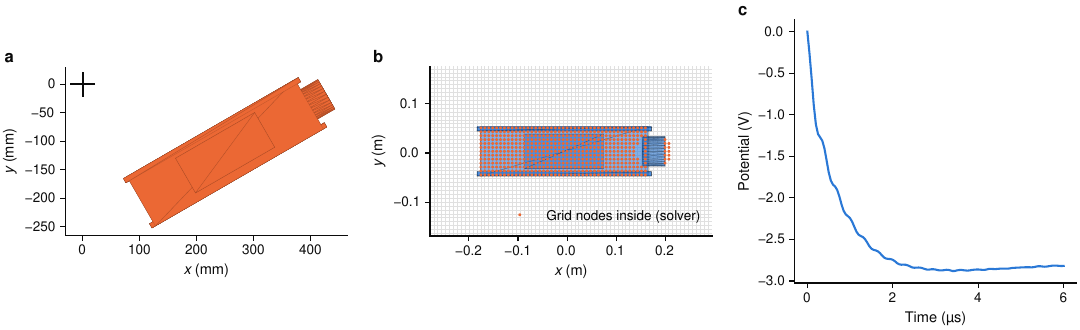}
\caption{\textbf{CAD import (example 16).} \textbf{a}, An STL export in millimetres with an offset origin and a tilt. \textbf{b}, The same mesh placed centred and axis-aligned by the input keys \code{units}, \code{anchor} and \code{rotate}; dots mark the grid nodes inside the object as seen by the solver. \textbf{c}, The imported spacecraft charges to its floating potential of \SI{-2.83}{V}.}
\label{fig:cad}
\end{figure*}

\paragraph{Mesh import} An STL icosphere ($5120$ triangles) classifies 20\,000 random points with no
inside--outside errors, and its signed distance agrees with that of the exact sphere to within the
facet sag. For two overlapping closed shells the generalised winding number in the overlap is
2.000, so the point is correctly inside, whereas ray parity would classify it as outside. A
\SI{2}{mm} plate, thinner than a cell, is hit by particles crossing it. Mesh placement by units,
anchor point, rescaling and rotation is exact to round-off, and the placement predicted by the CAD
import tool agrees with that of the solver (Fig.~\ref{fig:cad}).

\begin{figure}[tbp]
\centering
\includegraphics{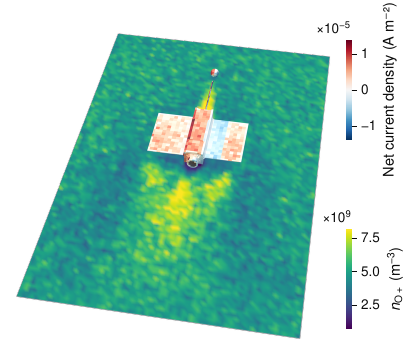}
\caption{\textbf{3U CubeSat in low Earth orbit (example 12).} Net surface current density on the spacecraft and O$^+$ density on a plane below it. Sunlit faces emit photoelectrons, shaded faces collect electrons, and an ion wake forms downstream.}
\label{fig:cubesat}
\end{figure}

\begin{figure*}[tp]
\centering
\includegraphics[width=\textwidth]{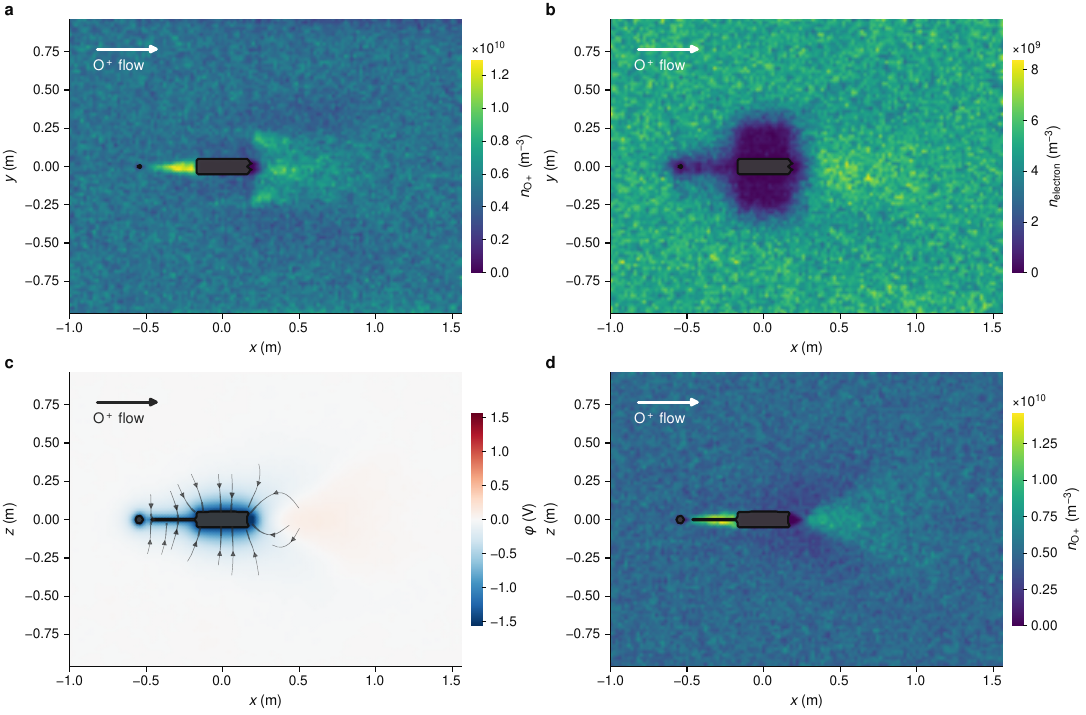}
\caption{\textbf{CubeSat in the O$^+$ flow along $+x$ (example 12).} \textbf{a}, O$^+$ density and \textbf{b}, electron density in the plane $z = \SI{3}{cm}$ through the bus. \textbf{c}, Potential with field lines and \textbf{d}, O$^+$ density in the plane $y = 0$. Arrows mark the direction of the O$^+$ flow.}
\label{fig:cubesat-slices}
\end{figure*}

\begin{figure}[tbp]
\centering
\includegraphics{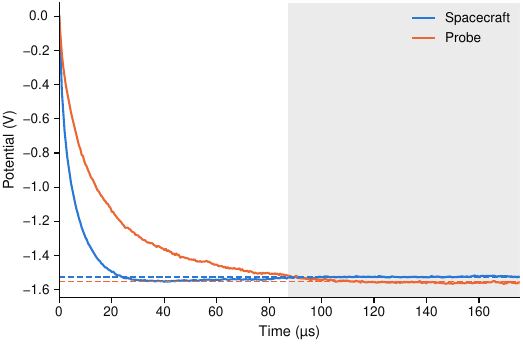}
\caption{\textbf{Charging of the CubeSat and the isolated probe (example 12).} Potentials of the spacecraft and the probe; the dashed lines are the means over the second half of the run (shaded), \SI{-1.52}{V} and \SI{-1.56}{V}.}
\label{fig:cubesat-charging}
\end{figure}

\paragraph{CubeSat in low Earth orbit} As a demonstration of the complete model, a 3U CubeSat
imported from STL, with two thin solar panels and a \SI{30}{cm} boom added as CSG primitives and an
electrically isolated spherical probe of radius \SI{2.5}{cm} mounted \SI{5}{cm} beyond the boom tip,
\SI{0.35}{m} ($4.7\,\lD$) ahead of the bus on the ram side, is placed in a mesothermal O$^+$ flow with a magnetic field,
the corresponding motional electric field, photoemission with self-shadowing and secondary
emission (Fig.~\ref{fig:cubesat}). The ionospheric plasma has typical low-Earth-orbit values~\cite{HastingsGarrett1996,Lai2011} $n = \SI{5e9}{m^{-3}}$,
$T_e = \SI{0.5}{eV}$ and $T_i = \SI{0.1}{eV}$ ($\lD = \SI{7.4}{cm}$), the O$^+$ ions flow past the
spacecraft at \SI{7.5}{km/s} (Mach 4.3 with respect to the ion sound speed), and
$B = \SI{30}{\micro T}$ is perpendicular to the flow. The domain of $128\times96\times96$ cells
with $\Delta x = \SI{2}{cm} = 0.27\,\lD$ ($2.56\times1.92\times1.92$~m) contains about
$4\times10^7$ macro-particles (16 per cell and species). After 7000 steps (\SI{175}{\micro s}) the
spacecraft floats at \SI{-1.52}{V} and the probe at \SI{-1.56}{V} (means over the second half of the
run, with fluctuations of \SI{0.01}{V}). The spacecraft reaches its floating potential within about \SI{25}{\micro s} and the probe within about \SI{90}{\micro s}; both potentials are steady over the second half of the run (Fig.~\ref{fig:cubesat-charging}). Both potentials are about $-3\,k_\mathrm{B}T_e/e$, since each is set
by the same balance of collected electron, collected ion and emitted photoelectron currents, which
depends only weakly on the size of the body; the probe, which lies outside the spacecraft sheath
in the undisturbed upstream plasma, floats \SI{0.04}{V} below the spacecraft. Sunlit faces have a
positive net current density because photoemission exceeds the collected electron current, shaded
faces collect electrons, and an ion wake with downstream ion focusing forms behind the body
(Fig.~\ref{fig:cubesat-slices}). Ions deflected by the negative probe are focused into a narrow beam
behind it, which runs along the boom (Fig.~\ref{fig:cubesat-slices}a).

\subsection{Reproducibility}

A run interrupted at a checkpoint and restarted reproduces the uninterrupted run bit for bit with
one thread per rank (the test compares particle count, kinetic energy and conductor potential); with
several threads per rank the results differ at the level of $10^{-16}$ because of the
order of OpenMP reductions. The parallel cell sort gives the same particle order as a serial
stable sort for 1, 3, 4 and 7 threads.

\section{Performance and scaling}
\label{sec:performance}

\subsection{Benchmark and machine}

Parallel performance was measured on a single shared-memory node with four Intel Xeon Platinum
8354H processors (Cooper Lake, 18 cores each, 72 cores and four NUMA domains, \SI{1.5}{TB} DDR4),
running Ubuntu 22.04 with GCC 11.4 (\code{-O3 -march=native}) and Open MPI 4.1.2. The benchmark is
a fully periodic thermal hydrogen plasma ($T_e = \SI{1}{eV}$, $T_i = \SI{0.1}{eV}$, 16 particles per
cell and species, $\Delta x = 0.5\lD$, $\wpe\Delta t = 0.1$, 40 steps without output). Every step
runs the complete cycle of Fig.~\ref{fig:cycle}, including migration, deposition, the Poisson
solve and the cell sort every 20 steps, so the timings represent production steps. Because the plasma is homogeneous and periodic, every step does the same work and the time per step does not drift during a run; 40 steps cover two cell-sort intervals and take between \SI{6}{s} (72 cores) and \SI{220}{s} (one core) of run time. The benchmark
driver and the results are part of the repository (\code{benchmarks/scaling}): it pins ranks and
threads to physical cores, keeps the faster of two runs per point and records the per-stage
timers, the number of multigrid levels and Poisson iterations, and the machine, compiler and MPI
versions. The machine is shared with other users; each point is the faster of two runs taken while
the machine was otherwise idle. Points repeated in a separate session agreed within 1--6\%, which
shifts the speed-ups slightly but not the absolute times.

Three ways of using the cores are compared: one MPI rank per core (``MPI only''), one rank per
socket with one OpenMP thread per core (``hybrid''), and a single rank whose threads span all
sockets (``OpenMP only'').

\subsection{Strong scaling}

\begin{figure*}[tp]
\centering
\includegraphics{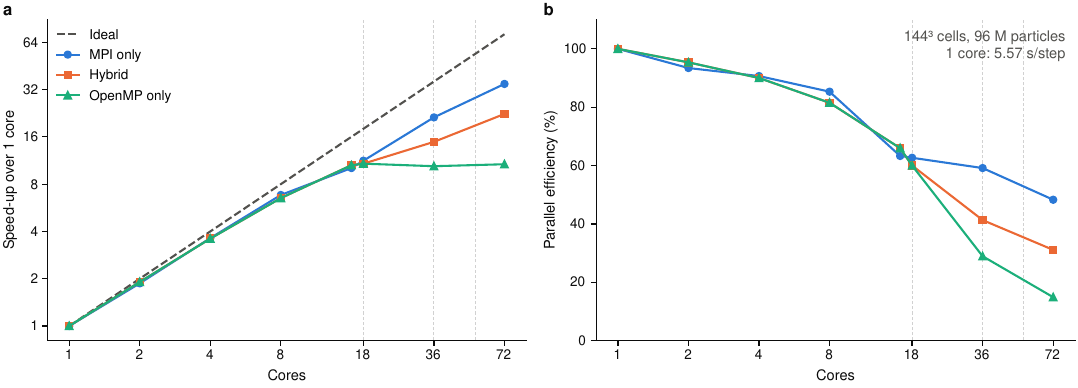}
\caption{\textbf{Strong scaling on a 72-core node} ($144^3$ cells, $9.56\times10^7$ particles; four Xeon Platinum 8354H, Open MPI 4.1.2). \textbf{a}, Speed-up over one core; \textbf{b}, parallel efficiency, for one MPI rank per core, one rank per socket with OpenMP threads (hybrid) and one rank with threads on all sockets (OpenMP only). Dashed vertical lines mark socket boundaries.}
\label{fig:strong}
\end{figure*}

For strong scaling the benchmark case has $144^3$ cells and $9.56\times10^7$ particles
(Table~\ref{tab:strong}, Fig.~\ref{fig:strong}). One core advances a particle by one step in
\SI{58}{ns}, including its share of the field solve, and needs \SI{5.57}{s} per step. With one MPI
rank per core the step time falls to \SI{0.160}{s} on 72 cores, a speed-up of 34.8 and a parallel
efficiency of 48\%. Within one socket the layouts are close: one rank with 18 threads is 4\% slower
than 18 MPI ranks. Across sockets the hybrid layout reaches a speed-up of 22.4, and the OpenMP-only
layout stops improving beyond one socket, because threads then access memory attached to other
sockets.

\begin{table*}[t]
\centering
\caption{\textbf{Strong scaling ($144^3$ cells, $9.56\times10^7$ particles).} Time per step and speed-up
relative to one core. Up to 18 cores the hybrid and OpenMP-only layouts are identical.}
\label{tab:strong}
\small
\begin{tabular}{@{}rrrrrrr@{}}
\toprule
 & \multicolumn{2}{c}{MPI only} & \multicolumn{2}{c}{hybrid} & \multicolumn{2}{c}{OpenMP only} \\
\cmidrule(lr){2-3}\cmidrule(lr){4-5}\cmidrule(l){6-7}
cores & ms/step & speed-up & ms/step & speed-up & ms/step & speed-up \\
\midrule
1  & 5572 & 1.0  & 5572 & 1.0  & 5572 & 1.0 \\
8  & 816  & 6.8  & 854  & 6.5  & 854  & 6.5 \\
18 & 494  & 11.3 & 516  & 10.8 & 516  & 10.8 \\
36 & 262  & 21.3 & 375  & 14.9 & 535  & 10.4 \\
72 & 160  & 34.8 & 249  & 22.4 & 520  & 10.7 \\
\bottomrule
\end{tabular}
\end{table*}

\subsection{Breakdown of the step time}

\begin{figure*}[tp]
\centering
\includegraphics{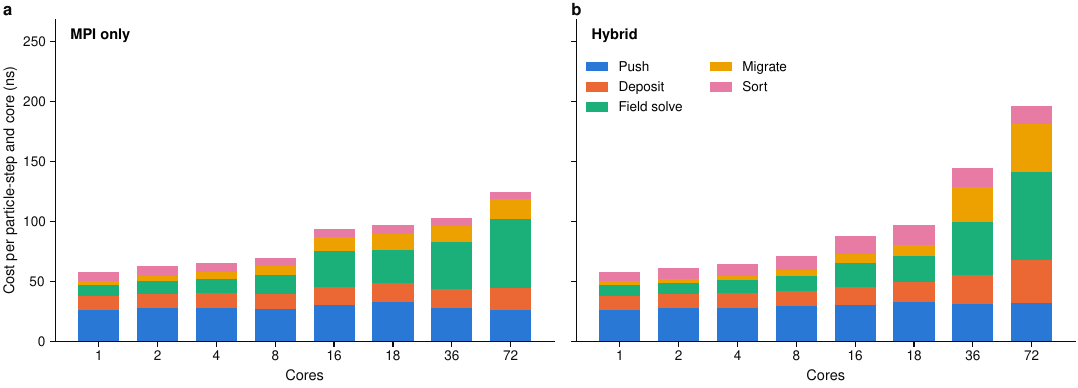}
\caption{\textbf{Breakdown of the step time.} Cost of each stage per particle-step and core in the strong-scaling runs, \textbf{a}, MPI only and \textbf{b}, hybrid. With perfect scaling all bars would have the height of the one-core bar.}
\label{fig:breakdown}
\end{figure*}

Figure~\ref{fig:breakdown} shows the cost of each stage in nanoseconds per particle-step and core;
with perfect scaling all bars would have the height of the one-core bar. Particle push and
deposition, which make up the bulk of the work, scale well in all layouts. The share of the field
solve grows from 16\% of the step on one core to 47\% on 72 MPI ranks. The multigrid hierarchy is
built per rank and is only coarsened while every rank keeps at least two cells per axis on the
coarser level (Section~\ref{sec:solver}); more ranks therefore mean fewer levels (five on one core,
three on 72 ranks) and a larger coarsest grid, which is smoothed rather than solved. The number of
CG iterations stays at 6--7, so convergence is not the limiting factor; the coarse-level work and
the global reductions in every iteration are. Migration of particles between ranks grows with the
number of subdomain boundaries but stays below 15\% of the step, and the cell sort takes 4--8\% of
the step in all layouts.

Across sockets, hybrid ranks spend more time than MPI-only ranks in migration (54 against
\SI{23}{ms} per step on 72 cores), deposition (48 against \SI{25}{ms}) and the field solve (97
against \SI{76}{ms}). Finding the particles that leave a rank is threaded, but their boundary
handling, removal, packing and unpacking run on one thread per rank, and the threaded deposition
sums one buffer per thread over the whole subdomain; both cost more when a rank is large.

\subsection{Weak scaling}

\begin{figure*}[tp]
\centering
\includegraphics{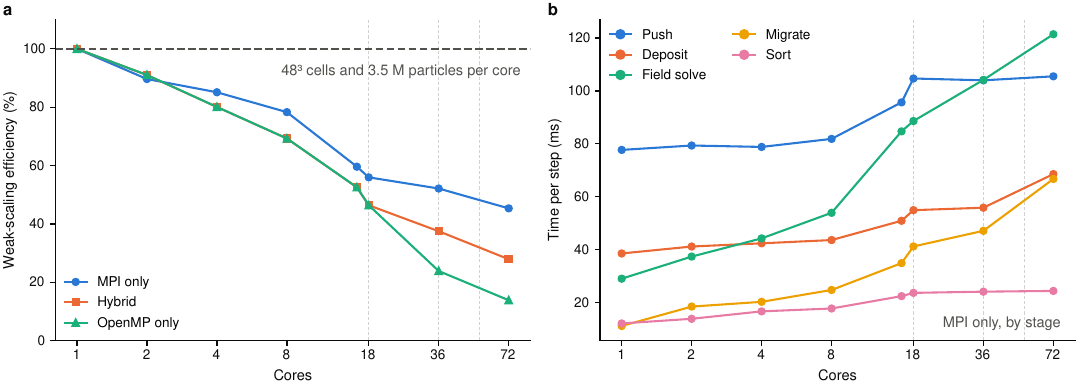}
\caption{\textbf{Weak scaling} with $48^3$ cells and $3.5\times10^6$ particles per core. \textbf{a}, Weak-scaling efficiency of the three layouts. \textbf{b}, Time per step of each stage for one MPI rank per core.}
\label{fig:weak}
\end{figure*}

With $48^3$ cells and $3.5\times10^6$ particles per core (on 72 cores $288\times192\times144$ cells and
$2.55\times10^8$ particles), the MPI-only step time grows from \SI{169}{ms} on one core to
\SI{372}{ms} on 72 cores, a weak-scaling efficiency of 45\% (Fig.~\ref{fig:weak}). Three effects
contribute. Filling a socket raises the push and deposition times per core by about 25\% (push
from 82 to \SI{105}{ms} between 8 and 18 cores) as the cores share the memory bandwidth of the
socket; across sockets the push time stays flat (105 to \SI{106}{ms}), as each socket brings its own
memory channels. The field solve grows from 29 to \SI{121}{ms} for the reasons given above.
Migration and deposition, which includes the halo exchange of the charge density, grow from 41 to
\SI{67}{ms} and from 55 to \SI{69}{ms}, respectively, between 18 and 72 cores.

\subsection{Threading of the solver and the cell sort}
\label{sec:perf-sort}

Two changes improved the performance of threaded ranks. First, several full-grid passes executed
in every MG-PCG iteration (the mean projection for periodic problems, the masking of fixed
nodes, field copies, the halo pack and unpack, and the set-up of the right-hand side) were serial;
with them threaded, the field solve on a $128^3$ periodic grid with 18 threads on one socket
dropped from 223 to \SI{73}{ms} per step, and its 18-thread speed-up rose from 2.7 to 8.1.

\begin{figure*}[tp]
\centering
\includegraphics{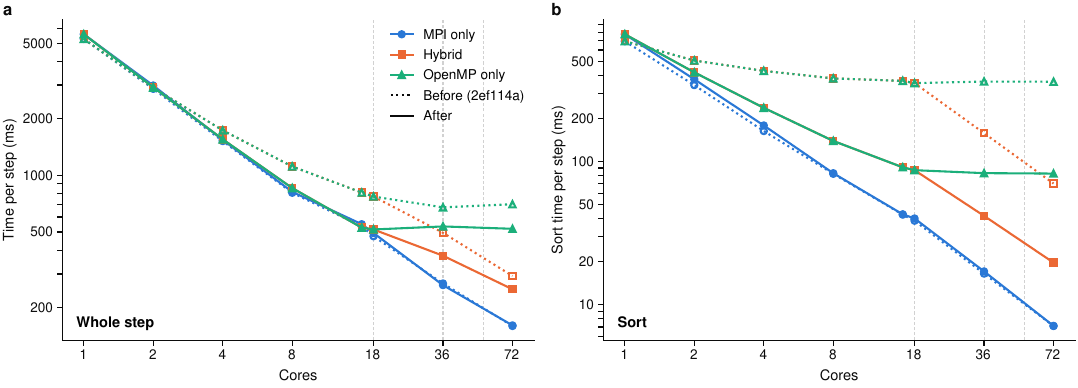}
\caption{\textbf{Effect of the parallel cell sort.} Strong scaling before (dotted, commit 2ef114a) and after (solid) the change: \textbf{a}, time per step; \textbf{b}, time spent in the sort, averaged over all steps.}
\label{fig:beforeafter}
\end{figure*}

Second, the periodic cell sort was a counting sort whose histogram and scatter passes ran on one
thread per rank; with one rank of 18 threads it took \SI{353}{ms} of a \SI{771}{ms} step. It is now
a parallel stable counting sort: every contiguous chunk of particles has its own histogram, and
the write offsets run cell by cell and, within a cell, chunk by chunk, so that every particle lands
where the serial stable sort would put it, for any number of threads. Table~\ref{tab:sort} and
Fig.~\ref{fig:beforeafter} compare complete strong-scaling sweeps before and after this change. The
sort cost of threaded ranks falls by a factor of four, and the step time of one rank with 18
threads from 771 to \SI{516}{ms}; on 72 cores the hybrid layout improves from 293 to \SI{249}{ms}
and, in weak scaling, from 771 to \SI{605}{ms}. MPI-only runs, with one thread per rank, are
unaffected (159 and \SI{160}{ms} on 72 cores in the two sweeps).

\begin{table}[t]
\centering
\caption{\textbf{Effect of the parallel cell sort in strong scaling ($144^3$ cells, $9.56\times10^7$
particles).} Times per step in ms; the sort runs every 20 steps and its cost is averaged over all
steps.}
\label{tab:sort}
\footnotesize
\begin{tabular}{@{}lrrrr@{}}
\toprule
 & \multicolumn{2}{c}{sort} & \multicolumn{2}{c}{step} \\
\cmidrule(lr){2-3}\cmidrule(l){4-5}
layout & before & after & before & after \\
\midrule
1 rank $\times$ 18 threads & 353 & 87 & 771 & 516 \\
hybrid, 2 $\times$ 18 & 158 & 42 & 495 & 375 \\
hybrid, 4 $\times$ 18 & 70 & 20 & 293 & 249 \\
OpenMP only, 72 threads & 360 & 82 & 702 & 520 \\
\emph{MPI only, 72 ranks} & \emph{7} & \emph{7} & \emph{159} & \emph{160} \\
\bottomrule
\end{tabular}
\end{table}

\subsection{Recommendations}

On this machine one MPI rank per core is the fastest layout: on 72 cores it is 1.6 times faster
than one rank per socket with threads and 3.3 times faster than a single rank on all cores. Within
one socket, one rank of 18 threads is within 4\% of 18 MPI ranks and is a reasonable choice when
fewer ranks are wanted, for example to reduce memory per rank or the number of halo cells. The
threads of one rank should not span sockets, and ranks and threads should be pinned to cores. Grid
dimensions with many small factors (such as $144 = 2^4\cdot3^2$) keep the per-rank cell counts even
through several multigrid levels for most rank counts; the number of levels is printed at start-up.

\section{Discussion and outlook}
\label{sec:discussion}

\picsp\ combines a uniform Cartesian grid, which keeps the particle push, deposition and domain
decomposition simple and fast, with an accurate representation of embedded objects. The
Shortley--Weller cut cells make the boundary second-order accurate, which reduces the capacitance
error of a sphere from $-4.6\%$ to $+0.08\%$ at the same resolution
(Section~\ref{sec:val-poisson}), and generalised winding numbers make CAD geometry usable without
mesh repair. Compared with codes built on unstructured meshes~\cite{Kuhn2021,Roussel2008,Marchand2012},
this approach needs no mesh generation for a new case, at the price of a resolution that is uniform
in space; features smaller than a cell are kept as conductors and in the particle--surface
intersection but are not resolved by the field. Compared with the large structured-grid
codes~\cite{Arber2015,Derouillat2018}, \picsp\ is electrostatic but adds what plasma--object
problems need: embedded conductors with floating potentials, surface emission, CAD import and
collisions with a neutral background.

The verification tests cover every major component, from the discretisation of the Poisson
equation to complete simulations of waves, instabilities, charging, probes and collisions, and
agree with theory to within the accuracy expected of each method. With resolved objects the
floating potential of a small sphere agrees with OML theory to $0.4\%$. One systematic deviation is
understood: the binary Coulomb collision rates lie a few per cent below the Spitzer values at
practical time steps, as reported for the Takizuka--Abe method~\cite{Wang2008}.

The present version has the following limitations, which define the next steps:
\begin{itemize}
\item The model is electrostatic with static magnetic fields. An electromagnetic or Darwin field
  solver would extend the code to inductive effects and high-current problems.
\item The particle push is non-relativistic, which restricts the code to particle energies well
  below the rest energy.
\item Objects are conductors. Dielectric surfaces, on which deposited charge stays where it lands,
  and the emission of negative ions, for example from dust grains, are not yet modelled.
\item The multigrid hierarchy becomes shallower as ranks are added, which limits the scaling of the
  field solve (Section~\ref{sec:performance}). Agglomerating the coarse levels on fewer ranks
  should remove this limitation; multi-node scaling has not yet been measured.
\item The domain decomposition is static. Problems with strongly non-uniform particle densities,
  such as wakes and sheaths, would benefit from dynamic load balancing.
\item The neutral background is uniform and is not depleted or heated by collisions; neutrals are not followed as particles, so neutral--neutral collisions are not modelled, as they are in codes that couple PIC with direct simulation Monte Carlo such as PICLas~\cite{Fasoulas2019}.
\item Objects must lie inside the domain along periodic axes.
\end{itemize}

\section{Conclusions}

We have presented \picsp, an open-source, MPI and OpenMP parallel 3D3V electrostatic
particle-in-cell code for plasma--object interaction. Objects of arbitrary shape, including
geometry imported from CAD, are embedded in a uniform grid with second-order cut-cell boundaries
and charged self-consistently as floating or biased conductors. Surface emission, uniform and
spatially varying magnetic fields, Monte Carlo collisions with a neutral background and binary
Coulomb collisions complete the model. The code has been verified against analytic and theoretical
results in tests that range from the Poisson solver to Langmuir probe characteristics and
collisional relaxation, and it reaches a speed-up of 35 on 72 cores of a shared-memory node. The
code, its test suite and sixteen documented example cases are available at
\url{https://github.com/sayanadhikari/picsp}.

\FloatBarrier
\section*{CRediT authorship contribution statement}
\textbf{Sayan Adhikari:} Conceptualization, Methodology, Software, Validation, Formal analysis, Visualization, Writing -- original draft.
\textbf{Rakesh Moulick:} Conceptualization, Methodology, Software, Validation, Writing -- review \& editing.
\textbf{Rinku Mishra:} Software, Validation, Visualization, Writing -- review \& editing.

\section*{Acknowledgements}
The authors thank Gunjan Sharma and Rupak Mukherjee for their contributions in the early phase of
the code.

\section*{Funding}
This research did not receive any specific grant from funding agencies in the public, commercial,
or not-for-profit sectors.

\section*{Declaration of competing interest}
The authors declare that they have no known competing financial interests or personal
relationships that could have appeared to influence the work reported in this paper.

\section*{Data availability}
The source code, all input files and the analysis scripts that produce the figures of this paper are
available at \url{https://github.com/sayanadhikari/picsp} under the MIT licence. The version
described in this paper, 3.0.0, is archived on Zenodo with the DOI
\href{https://doi.org/10.5281/zenodo.23932321}{10.5281/zenodo.23932321}~\cite{PICSP3D_v300}.

\section*{Declaration of generative AI and AI-assisted technologies in the manuscript preparation process}
During the preparation of this work the authors used Claude (Anthropic) in order to improve the
language and readability of the manuscript. After using this tool, the authors reviewed and edited
the content as needed and take full responsibility for the content of the published article.

\bibliographystyle{elsarticle-num}
\bibliography{references}

\end{document}